\documentclass[11pt]{article}
\usepackage[margin=1in]{geometry}
\usepackage{amsmath,amssymb,amsthm,booktabs,array,graphicx,caption,float,enumitem,natbib,microtype,setspace}
\usepackage[T1]{fontenc}
\usepackage{lmodern}
\usepackage[colorlinks=true,linkcolor=black,citecolor=black,urlcolor=blue]{hyperref}
\graphicspath{{figures_growth/}{figures_exposed_composition/}{figures_age_hazards/age_ii_lambda0/}{figures/}}
\usepackage[section]{placeins}

\newtheorem{proposition}{Proposition}

\newtheorem{remark}{Remark}
\newcommand{\Ucal}{\mathcal U}

\newcommand{\Gcal}{\mathcal G}
\newcommand{\fignotes}[1]{\par\begin{minipage}{.96\textwidth}\footnotesize
Notes: #1
\end{minipage}}

\title{\textbf{Age Meets AI}\\[0.4em]\large\textbf{Workforce Age, Demographic Renewal, and the Speed of Automation}\thanks{This paper builds on ``Too Old to Adjust. Aging and the Speed of Automation Adoption'' \citep{levyyeyati2026old} and extends the analysis to demographic renewal.}}
\author{Eduardo Levy Yeyati\\Universidad Torcuato Di Tella \& IDB \and Danilo Trupkin\\Department of Economics\\Universidad de San Andr\'es}
\date{December 2026}

\begin{document}
\maketitle

\begin{abstract}
Aging economies may have the greatest need for automation but the least flexibility to make productive use of it. We distinguish two demographic margins: the age of workers whose jobs are exposed and the renewal of the workforce. In a model with limited adjustment capacity calibrated to U.S. labor market data, age mainly affects adjustment costs and the socially optimal speed of adoption, whereas renewal mainly affects the gains from AI. Under the benchmark calibration, adoption should be slowest when exposure falls on prime-age workers. Older workers have weaker earnings recovery and higher exit probabilities, but shorter remaining working lives, and retirement can absorb part of the job elimination. The ranking is conditional on the calibration. When exposure is concentrated in a single age group, age also affects the gains, through the time reemployed workers remain active. In the strong-complementarity benchmark, a zero-immigration counterfactual relative to a stable workforce reduces the gains from AI per potential worker-year by about 6--7 percent at a common adoption speed in the two OECD productivity scenarios, yet lengthens the optimal transition by at most 0.3 years. Most of the shortfall in complementary labor arises after adoption is nearly complete. The demographic determinants of the desirable speed of automation thus need not coincide with those of its economic gains.
\end{abstract}


\section{Introduction}

Automation is often seen as an answer to demographic decline. As the workforce ages and shrinks, machines can take over the tasks for which workers are missing. There is evidence for this view: aging economies adopt more industrial robots \citep{acemoglu2022}, and lower birth rates are associated with faster growth of GDP per working-age adult, which has been attributed to labor-saving technology \citep{acemogluetal2026}. The argument is most compelling if human labor is largely substitutable, or if workers can readily acquire new skills. The latter requires a capacity for occupational reallocation that aging economies may lack. The argument also leaves out two things. Automation displaces workers, and part of the productive value they embody is lost in the adjustment. And when human-AI complementarity is strong, the gains from AI depend on the labor that remains to work alongside it. The economies with the greatest need for automation may then have the least flexibility to make productive use of it.

This paper asks how demography shapes the socially optimal speed of adoption and the gains from AI. We separate two margins that are often treated as one. The first is \emph{age}: how old are the workers whose jobs are exposed today? The second is \emph{renewal}: at what rate do new cohorts replace those who retire over the following decades? A workforce can be old today and renew itself quickly, or be young today and renew itself slowly. We find that each margin works mainly through a different channel. The age of the exposed workers mainly affects the costs of adjustment, and through them the optimal speed of adoption. Renewal mainly affects the long-run gains and leaves the optimal speed almost unchanged. The separation is one of degree. Between extreme cases, in which all the exposed workers are young or all are older, age also moves the gains, because reemployed older workers have few years left to complement the technology. For a moderate change in the composition of exposure, this effect is small.

There are two routes through which displacement destroys productive value. First, workers who are reemployed often suffer persistent earnings losses. Those losses combine firm-specific knowledge, occupational and task-specific capital, match quality, and employer rents; we work with their combined effect on earnings. Second, displacement may end in permanent exit, through discouragement, inactivity, or early retirement. In that case, productive value that could have returned after successful adjustment is lost for the rest of the worker's active horizon. The first route depends on how much earnings capacity survives reemployment. The second depends on both the exit probability and remaining active life.

The model holds the final amount of automation fixed and lets a planner choose the speed of adoption. Faster adoption compresses the same mass of job elimination into a shorter interval. All displaced workers enter one common adjustment system with finite capacity, as in \citet{levyyeyati2026}, so a faster transition means longer queues and more permanent exit. If positions vacated through retirement are not refilled, which we call job attrition, part of the elimination displaces no one. We impose no age-specific welfare weights or adjustment technologies: age enters only through earnings at risk, earnings retained after reemployment, exit probabilities, and a remaining horizon that accounts for retirement. Earnings at risk and exit rise with age, while the horizon and the share of earnings retained fall. The sign of the total effect is therefore an empirical matter.

This formulation has two practical advantages. It avoids calibrating specific capital, match quality, and occupational downgrading separately, using the observed earnings losses to discipline their combined effect rather than trying to identify each separately. And it distinguishes the static expected loss per displacement from the additional cost that depends on the path of the transition, through the time displaced workers wait for a new job and the exit induced by congestion.

To study renewal, we let the gains from AI depend on complementary labor, that is, on employment in tasks that are not automated. Its supply has three sources: the demographic path of the workforce, the cohorts that would have entered exposed jobs and are redirected, and the displaced workers who are reemployed. We compare a stable workforce with the zero-immigration series of the Census projections, holding fixed the age of the exposed workers and the technology. Zero immigration is a counterfactual. We use it as the benchmark to isolate the effect of slower domestic renewal; the Census series with immigration provide alternative paths, not estimates of the causal effect of immigration.

The loss is calibrated with the January 2024 Displaced Worker, Employee Tenure, and Occupational Mobility Supplement of the Current Population Survey (CPS) and its replicate weights, and the common resolution rate with training records from the Workforce Innovation and Opportunity Act (WIOA). The composition of exposure combines CPS employment with occupational scores of exposure to language models. The gains from AI are taken from two OECD scenarios \citep{filippucci2024}, which project increases in labor productivity of about 4 and 9 percent over ten years; we refer to them as the lower and upper scenarios. The elasticity of substitution and the capacity of the adjustment system are set as scenarios or explicit normalizations, and we report how the results change across them.

The first result is that the optimal speed is not monotone in age. The expected loss per displaced worker is equivalent to 1.20, 2.10, and 2.02 years of average earnings for young, prime-age, and older workers. To isolate the role of age, we compare economies in which all the exposed workers belong to a single age group. When every position vacated through retirement is refilled, the optimal speed under the lower OECD productivity scenario takes adoption from 5 to 95 percent in 16.6 years if the exposed are young, 22.9 years if they are prime-age, and 20.1 years if they are older. Under the upper scenario all three transitions are faster and the ordering is the same. Under the benchmark calibration, prime-age exposure warrants the slowest transition in both scenarios for every rate of job attrition examined, and also when the gains depend on complementary labor, a case we evaluate at an intermediate rate of attrition. Prime-age workers combine high earnings with a long remaining horizon, so speeding up adoption is costliest when they are exposed. Per displacement, older workers lose almost as much as prime-age workers, and the difference is within sampling error. But speeding up the transition costs less when older workers are the ones exposed. Few active years remain, so the additional exits caused by congestion destroy less value. And when positions vacated through retirement are not refilled, retirement absorbs part of the job elimination: if at least a quarter of them are left unfilled, it absorbs between a fifth and four fifths of the jobs eliminated under older exposure, depending on that share and on the speed of adoption. The ranking is conditional: in the lower scenario, and when only some of the vacated positions are left unfilled, older exposure can warrant the slowest transition if congestion is weaker or lost human capital is valued more. In a mixed economy, a moderately older composition of exposure changes the optimal speed little unless job attrition is high. Conditional sampling uncertainty in the CPS moments leaves the ordering clearer in the upper OECD scenario than in the lower one (Appendix~\ref{app:sens}).

The second result is that renewal changes the gains much more than the speed. We take as a case of strong human-AI complementarity an elasticity of substitution between the technology and complementary labor of 0.23, the value estimated across tasks in software production. Zero immigration then lowers the aggregate gains from AI by 15.9 percent in the lower scenario and 16.7 percent in the upper one, relative to a stable workforce and when both economies adopt at the same speed. Part of this is scale. The gains from AI per potential worker-year, that is, per year of the employment that the population would supply without AI, fall by 6.2 and 7.1 percent. This fall is conditional on strong complementarity: at the common reference speed it holds for elasticities below about 0.53 and reverses above. Near that threshold the sign depends on the speed at which the economies are compared. The optimal speed, by contrast, barely changes: the transition from 5 to 95 percent adoption lengthens by 0.3 and 0.1 years.

The level of the gains and the optimal speed decouple because of timing. Automation is nearly complete within about two decades, whereas smaller cohorts reduce the workforce gradually. In the strong-complementarity case, about 93 percent of the discounted fall in the gains occurs after year 20. Slower renewal therefore reduces the level of the gains but hardly changes what is gained by adopting somewhat faster or slower. Automation remains worthwhile in both cases, but it contributes less when renewal is slower. If complementarity is strong, economies with stronger demographic renewal may therefore preserve more of the gains from AI, other things equal. The benchmark comparison keeps renewal out of the queue of displaced workers to isolate its effect on complementary labor. The result also holds when renewal affects the queue.

The contribution is to show that the demographic determinants of the desirable speed of automation need not coincide with those of its economic gains. In \citet{levyyeyati2026}, speed matters because it strains limited adjustment capacity. Here, even with a common adjustment technology across age groups, changing the age of exposed workers changes the marginal loss from faster adoption. We also let the benefit depend on the renewal of complementary labor, which can change its level substantially without much changing the incentive to speed up adoption. The results are conditional on the calibrated scenarios: each one changes a single demographic margin and holds the rest of the economy fixed, an exercise different from a forecast or a comparison across countries. The gains isolate the incremental contribution of AI at a given complementary labor input, and should be read separately from changes in GDP, GDP per capita, or productivity.

Section~\ref{sec:lit} discusses the related literature. Sections~\ref{sec:env} and~\ref{sec:loss} present the model, and Section~\ref{sec:empirical} the calibration. Section~\ref{sec:quant} reports the results, Section~\ref{sec:policy} discusses their interpretation, and Section~\ref{sec:conclusion} concludes. Appendix~\ref{app:proof} contains the proof of Proposition~\ref{prop:composition}, Appendix~\ref{app:empirical} the construction of the data, Appendix~\ref{app:numerical} the numerical method, and Appendices~\ref{app:sens} to~\ref{app:exit} additional results.

\section{Related literature}\label{sec:lit}

This paper is related, first, to work on how fast automation should proceed and on the cost of adjustment. \citet{berajazorzi2025} show that automation is excessive when displaced workers reallocate slowly and cannot borrow, and that a government would slow it down on efficiency grounds. \citet{guerreiro2022} find that it is optimal to tax robots while the current generations of routine workers remain active, and not after they retire. In \citet{levyyeyati2026}, limited adjustment capacity makes the permanent cost of a transition depend on its speed. We share with these papers the idea that speed has a social cost. Our question is how the speed-sensitive loss, including the loss from congestion-induced exit, varies with the age of the workers exposed even when adjustment technology is common. Our optimal speeds are the choices of a planner; comparing them with the speed of a market economy would require modeling private adoption decisions.

The paper also builds on the literature on human capital and displacement. Displaced workers suffer persistent earnings losses \citep{jacobson1993,stevens1997,couchplaczek2010,davisvonwachter2011}, job loss affects the later employment and retirement of older workers \citep{chanstevens2001,chanstevens2004}, and part of human capital is specific to the firm, the industry, the occupation, or the task \citep{altonjishakotko1987,topel1991,neal1995,kambourov2009,poletaevrobinson2008}. Specific skills also shape how economies reallocate labor. In \citet{charihopenhayn1991} technologies diffuse with a lag because each one requires its own skills. In \citet{rogerson2005} workers who leave declining sectors may become non-employed, while expanding sectors grow through new entrants. \citet{adao2024} show that when a technology requires skills that differ more from those used elsewhere, adjustment is slower and relies more on the entry of young generations than on the reallocation of older incumbents. The evidence points the same way: \citet{porzio2022} attribute nearly half of the global decline in agricultural employment to new cohorts, and \citet{dauth2021} find that in Germany the adjustment to robots fell mostly on young entrants, while incumbents had more stable employment. \citet{cociubamacgee2026} show that slower population growth raises the output cost of sectoral reallocation. These papers highlight the importance of new entrants for reallocation. We ask a related but distinct question: how the age of displaced workers shapes the cost of going faster, and how the entry of later cohorts shapes the gains from the technology. In the benchmark, renewal affects the supply of complementary labor but not the adjustment queue, allowing us to distinguish the two channels. We then allow the exposed and complementary stocks to evolve jointly.

A third line of work studies how demography shapes the adoption of technology. \citet{acemoglu2022} show that aging leads to more industrial automation, because middle-aged workers become scarce, and \citet{acemogluetal2026} associate lower birth rates with higher growth of GDP per working-age adult, which they attribute to a labor-saving response of technology. \citet{abeliansky2023} also study automation and demographic change, and \citet{bassojimeno2021} and \citet{kuncz2026} do so in general equilibrium. In \citet{crouzet2026}, the age of consumers shapes how fast firms adopt. Other work finds that older workforces, or fewer young entrants, slow adoption or investment in technology: \citet{nguyenpeng2026} for local labor markets in the United States and \citet{vombaur2026} for German firms that lose young trainees. The closest comparison is \citet{lehr2026}, in whose model an aging workforce slows adoption and innovation but barely alters the productivity gains from a shock similar to AI: the two are approximately separable, because adoption and innovation respond with constant elasticities. Here demography does alter the gains when complementarity is strong, even though renewal barely alters the optimal speed. Slower renewal reduces the gains from the same technology because it reduces the labor that complements it. These papers study observed adoption and aggregate growth. Our object is the desirable speed of a transition with a given potential and the gains it yields. We hold innovation fixed, a response that several of them emphasize, so our comparisons isolate the role of complementary labor.

Finally, the paper uses the idea that tasks left to humans can limit the gains from automation. The distinction between tasks that are automated and tasks that are not follows the task-based literature \citep{autor2003,acemoglu2018,acemoglu2019}. \citet{aghion2017} stress that growth may be constrained by what is essential and hard to improve, and \citet{jonestonetti2026} develop this argument with weak links. \citet{demirer2026} document it in software, where faster coding raises final output less, because later stages still depend on people, whereas the estimates of \citet{humlum2021} and \citet{gregory2022} for earlier automation point to weaker complementarity. We take this mechanism and its measurement as given and use them to discipline a range for the elasticity of substitution. To them we add the demographic path of the labor that complements the technology. This is what links the renewal of the workforce to the gains from AI.

\section{Environment}\label{sec:env}

\subsection{Age composition and exposure}

Workers belong to age groups $j$: young (20--34), prime age (35--54), and older (55--67). Let $s_j\geq0$ denote the share of exposed jobs belonging to group $j$, with $\sum_j s_j=1$. Exposure determines how the jobs eliminated by the technology are distributed across groups. The share of each group among displaced workers also depends on job attrition, defined below. The total number of jobs eliminated over the transition is the same in the benchmark exercises. The age exercises also hold the total workforce fixed, in order to isolate the effect of composition. The renewal exercises of Section~\ref{sec:renewal} let the workforce change over time.

\subsection{Automation and displacement}

Let $\kappa$ be the speed of adoption, which the planner chooses, and let $A(t;\kappa)$ be the share of the technological frontier adopted at time $t$, with $t$ measured in years. Adoption starts from an initial share $A_0$ and follows a logistic path:
\begin{equation}
 A(t;\kappa)=\frac{1}{1+\left(\frac{1-A_0}{A_0}\right)e^{-\kappa t}},
 \qquad A_0\in(0,1),\quad \kappa\geq0.
\end{equation}
Adoption takes $2\ln(19)/\kappa$ years to go from 5 to 95 percent. We use this duration to express speeds in years. Let $z(t;\kappa)$ be the share of the initially remaining frontier, $1-A_0$, that has been adopted by time $t$:
\begin{equation}
 z(t;\kappa)=\frac{A(t;\kappa)-A_0}{1-A_0}.
\end{equation}
Let $\bar\imath$ be total job elimination: the mass of jobs that the technology eliminates over the whole transition, expressed as a fraction of the initial workforce. Let $\Phi(t;\kappa)$ be the elimination flow, the mass of jobs eliminated per year at time $t$:
\begin{equation}\label{eq:phi}
 \Phi(t;\kappa)=\bar\imath\dot z(t;\kappa)
 =\frac{\bar\imath}{1-A_0}\kappa A(t;\kappa)[1-A(t;\kappa)],
\end{equation}
where a dot denotes a derivative with respect to time. With this normalization, $\int_0^\infty\Phi(t;\kappa)dt=\bar\imath$ for every $\kappa>0$. The speed of adoption therefore changes the timing and concentration of job elimination and leaves its total unchanged.

Let $\Psi_j=s_j\Phi$ be the elimination flow that falls on group $j$. Let $E_j$ be the stock of that group's positions still to be eliminated. It starts at $E_j(0)=s_j\bar\imath$ and falls as jobs are eliminated: $\dot E_j=-\Psi_j$. Let $\delta_{W,j}$ be the retirement hazard of workers in group $j$, and let $\lambda\in[0,1]$ be the fraction of the positions vacated through retirement that is not refilled. Effective job attrition is the product of the two, $\delta_{J,j}=\lambda\delta_{W,j}$. The subscripts $W$ and $J$ stand for workers and jobs. Each year, retirement vacates $\delta_{J,j}E_j$ positions that are not refilled. These positions absorb part of the elimination, and only the rest displaces workers. Let $\Phi_j^d(t)$ be forced displacement, the elimination that retirement does not absorb:
\[
 \Phi_j^d(t)=\max\{0,\Psi_j(t)-\delta_{J,j}E_j(t)\}.
\]
The data on worker retirement identify $\delta_{W,j}$ but not the fraction $\lambda$. We treat $\lambda$ as a scenario parameter and vary it over its full range. The age exercises have two benchmarks: $\lambda=0$, which means no job attrition, and $\lambda=1$. Intermediate values serve as sensitivity analysis. Section~\ref{sec:resage} is the exception and uses $\lambda=0.5$. The renewal exercises also use $\lambda=0.5$, with $\lambda=0$ and $\lambda=1$ as robustness checks. At $\lambda=0$, total forced displacement equals total job elimination. At $\lambda>0$, it also depends on the speed of adoption and on the composition of exposure.

\subsection{One common adjustment system}

Let $U_j(t)$ be the stock of unresolved workers in group $j$: workers displaced by the transition who have neither found a job nor left the labor force. We start with $U_j(0)=0$ for all groups. Let $Z$ be adjustment capacity, and let $q_t$ be the queue load, the total unresolved stock generated by this transition relative to capacity. All groups share one adjustment technology:
\begin{equation}\label{eq:queue}
 \dot U_j(t)=\Phi_j^d(t)-h(q_t)U_j(t),\quad
 q_t=\frac{\sum_k U_k(t)}{Z},\quad
 h(q)=\frac{h_0}{1+q},
\end{equation}
where $h(q)$ is the case-resolution hazard, the rate at which workers leave the queue. Its reference value, in the absence of additional congestion from this displacement wave, is $h_0$. Let $U=\sum_k U_k$ be the total unresolved stock. With $\lambda=0$, the inflow of each group is proportional to its share of exposure, and all groups leave the queue at the same rate, so $U_j=s_jU$. With $\lambda>0$, attrition differs by age and this proportionality generally fails.

When a worker of group $j$ leaves the queue, the worker either finds a job or leaves the labor force permanently. Let $x_j(q)$ be the probability of permanent exit:
\begin{equation}\label{eq:exit}
 x_j(q)=\Lambda\!\left(\operatorname{logit}\bar x_j+\eta_q q\right),
 \qquad \Lambda(y)=\frac{1}{1+e^{-y}},
\end{equation}
where $\bar x_j$ is the empirical reference exit probability. We treat it as the benchmark in the absence of additional congestion from the modeled AI displacement wave; it may already reflect historical labor-market frictions. The coefficient $\eta_q$ measures the response of exit log-odds to additional queue load and is common across age groups. It is a scenario parameter, not an estimate.

\subsection{Demographic renewal and complementary labor}\label{sec:renewal}

The age of the workers initially exposed and the renewal of the workforce are different demographic margins. The first is the composition of exposure, $\mathbf s=(s_j)$, which determines who is displaced and what is lost. The second is the renewal path, which we index by $c$: the flow of cohorts that enter, age, and retire over the following decades. It determines how much labor is available to work alongside the technology. Any $\mathbf s$ can be combined with any renewal path. We compare two paths. The \emph{stable} path keeps the initial stock and its age structure constant. The \emph{zero-immigration} path follows a Census projection series. Section~\ref{sec:caldemo} describes them, and Appendix~\ref{app:renewal} reports the Census series with immigration.

Complementary labor is employment in tasks that are not automated. Let $L^N(t)$ be its stock, measured as a fraction of initial total employment.\footnote{The superscript $N$ on $L$ always denotes complementary labor. $N$ without $L$ counts employment in the CPS, as in equation~\eqref{eq:horizon}. $L_j$, with only a group subscript, is the transition loss of equation~\eqref{eq:Lj}.} The stock has three sources:
\begin{equation}\label{eq:N}
 L^N(t;\kappa,\mathbf s,c)=L^N_{\mathrm{dem}}(t;c)+\mu L^N_{\mathrm{coh}}(t;\kappa,c)+\sum_jL^N_{\mathrm{re},j}(t;\kappa,\mathbf s).
\end{equation}
The first, $L^N_{\mathrm{dem}}$, is the non-exposed employment that the renewal path would generate without AI. The second, $L^N_{\mathrm{coh}}$, is the stock formed by cohorts that would have entered exposed jobs. The inflow into this stock is the entry into exposed jobs that would occur without AI, multiplied by $z(t;\kappa)$, the share of those jobs already eliminated. The parameter $\mu\in[0,1]$ is the fraction of these cohorts that is redirected to complementary work. The third, $L^N_{\mathrm{re},j}$, is the stock of displaced workers who were reemployed, remain active, and are currently in group $j$. It evolves as follows:
\begin{equation}\label{eq:NR}
 \dot L^N_{\mathrm{re},j}=[1-x_j(q_t)]h(q_t)U_j+\pi_{j-1}L^N_{\mathrm{re},j-1}-(\delta_{W,j}+\pi_j)L^N_{\mathrm{re},j},
\end{equation}
where $\pi_j$ is the rate of passage to the next age group. For older workers, $\pi_j$ is the rate at which they reach age 67. The term with $\pi_{j-1}$ is zero for the young, who have no preceding group. Reemployed workers therefore age and retire. The younger they are when reemployed, the longer they add complementary labor.

We assume that renewal does not enter the queue in equation~\eqref{eq:queue}. Displacement depends only on the jobs initially exposed and on their attrition. For a given speed and a given $\mathbf s$, the transition loss is therefore the same on every renewal path. Renewal operates only through the gross benefit.

\section{The transition loss}\label{sec:loss}

\subsection{One benchmark and two destinations}

Consider a worker of group $j$ who is not displaced. Let $w_j$ be the worker's pre-displacement productive value, measured relative to the weekly earnings of the average employed worker. Let $\beta$ be the annual discount rate, let $T=67$ be the age at which working life ends, and let $\delta_W(a)$ be the retirement hazard at age $a$, constant within each year of age. Let $R(a)$ be the remaining horizon at age $a$: the expected discounted number of active years until $T$. The horizon of group $j$, $R_j$, is the employment-weighted average of $R$ over the ages in the group:
\begin{equation}\label{eq:horizon}
 R(a)=\int_0^{\max\{T-a,0\}} e^{-\beta u-\int_0^u\delta_W(a+v)dv}du,
 \qquad R_j=\frac{\sum_{a\in j}N_a R(a+0.5)}{\sum_{a\in j}N_a},
\end{equation}
where $N_a$ is weighted employment at reported age $a$. We evaluate $R$ at the midpoint of each reported age, $a+0.5$. The horizon is zero when $a+0.5\geq T$. As a robustness check, Table~\ref{tab:constant_hazard} replaces $\delta_W(a)$ with a constant hazard for each age group and evaluates the horizon at the group's mean age. If the worker is not displaced, the present value of the worker's output is $w_jR_j$. This is the benchmark against which we measure losses.

Now suppose that the worker is displaced. Let $\gamma_j>0$ be the observed earnings-retention ratio, which we use as a proxy for the fraction of pre-displacement productive value a reemployed worker retains. The benchmark estimates are below one. If the worker is reemployed, the permanent loss, $\ell_j^{\mathrm{re}}$, is:
\begin{equation}
 \ell_j^{\mathrm{re}}=(1-\gamma_j)w_jR_j.
\end{equation}
If the worker leaves the labor force permanently, none of the benchmark value returns. The loss, $\ell_j^{\mathrm{exit}}$, is:
\begin{equation}
 \ell_j^{\mathrm{exit}}=w_jR_j.
\end{equation}
Let $\ell_j$ be the expected loss when displacement is resolved immediately and the exit probability is fixed at $x_j$:
\begin{equation}\label{eq:eq5}
 \ell_j=w_jR_j\left[1-(1-x_j)\gamma_j\right]
 =w_jR_j\left[(1-\gamma_j)+\gamma_jx_j\right].
\end{equation}
The first term is value permanently lost even after reemployment; the second is the additional retained value lost if the worker exits.

\subsection{Dynamic accounting}

Equation~\eqref{eq:eq5} gives the loss when displacement is resolved immediately. The planner's loss also depends on how long adjustment takes and on how exit responds to congestion. Four discounted integrals summarize the transition. $J$ measures the progress of adoption, $D_j$ displacement, $\Ucal_j$ time spent in the queue, and $X_j$ permanent exits:
\begin{align}
 J(\kappa)&=\int_0^\infty e^{-\beta t}z(t;\kappa)dt,\\
 D_j(\kappa;\mathbf s)&=\int_0^\infty e^{-\beta t}\Phi_j^d(t)dt,\\
 \Ucal_j(\kappa;\mathbf s)&=\int_0^\infty e^{-\beta t}U_j(t)dt,\\
 X_j(\kappa;\mathbf s)&=\int_0^\infty e^{-\beta t}x_j(q_t)h(q_t)U_j(t)dt.
\end{align}
Let $L_j$ be the transition loss per unit of exposure to group $j$, defined for $s_j>0$. In a mixed economy, group $j$ contributes $s_jL_j$ to the transition loss:
\begin{equation}\label{eq:Lj}
 s_j L_j(\kappa;\mathbf s)=\nu_Hw_j\left[(1-\gamma_j)R_jD_j
 +\gamma_j\Ucal_j+\gamma_jR_jX_j\right],
\end{equation}
where the scale $\nu_H$ converts wage value into units of output. A group with $s_j=0$ contributes zero. Pure exposure to group $j$ is the case $s_j=1$.

The three terms represent distinct components of the loss: the productive value destroyed upon displacement, which is lost even if the worker is reemployed; the retained value that stays idle while the worker is in the queue; and the retained value lost permanently when the worker exits. We use the same group-level expected horizon for displacement and exit, rather than tracking individual ages and the remaining horizon as workers spend time in the queue. This is reduced-form accounting rather than an exact individual life-cycle calculation.

Let $g_A$ be the output gain from AI once the transition is complete. This gain is net of implementation and complementary costs. Let $\alpha_L$ be labor's baseline income share. The gross benefit is $(g_A/\alpha_L)J(\kappa)$. The planner chooses $\kappa$ to maximize the net surplus $W$, the gross benefit minus the transition loss:
\begin{equation}\label{eq:welfare}
 \max_{\kappa\geq0}W(\kappa;\mathbf s)
 =\frac{g_A}{\alpha_L}J(\kappa)-\sum_js_jL_j(\kappa;\mathbf s).
\end{equation}
The net surplus is a reduced-form measure of social surplus: wages are taken as given, and it should be read separately from household utility and from welfare in general equilibrium.

The gross benefit in equation~\eqref{eq:welfare} is linear in the progress of adoption, $J$. It does not depend on the labor available to complement the technology. We use it in the age exercises, except in Section~\ref{sec:resage}, which repeats them with the benefit defined next.

\subsection{Complementary labor and the gross benefit}\label{sec:ces}

In the renewal exercises, the gross benefit depends on complementary labor. Let $n_t=L^N(t)/L^N(0)$ be complementary labor relative to its initial level. Let $\xi_t=1+\Gamma z(t;\kappa)$ be the technology input, where $\Gamma$ is the scale of the technology. Output, $F(\xi,n)$, is normalized to one at the initial date and has a constant elasticity of substitution between the two inputs:
\begin{equation}\label{eq:ces}
 F(\xi,n)=\left[\omega \xi^{\rho}+(1-\omega)n^{\rho}\right]^{1/\rho},\qquad \rho=1-\frac1\sigma,
\end{equation}
where $\sigma$ is the elasticity of substitution and $\omega$ is the weight of the technology. At $\sigma=1$, the function becomes $F=\xi^{\omega}n^{1-\omega}$. Let $G_t$ be the gain attributable to AI, that is, output with the technology minus the output that the same labor would produce without it:
\begin{equation}\label{eq:gain}
 G_t=F(1+\Gamma z_t,n_t)-F(1,n_t).
\end{equation}
Let $B$ be the gross benefit, the discounted sum of these gains divided by $\alpha_L$. Let $C$ be the transition loss of the economy. The planner's problem becomes:
\begin{equation}\label{eq:welfareCES}
 B(\kappa;\mathbf s,c)=\frac{1}{\alpha_L}\int_0^\infty e^{-\beta t}G_t\,dt,
 \qquad \max_{\kappa\geq0}\;W(\kappa;\mathbf s,c)=B(\kappa;\mathbf s,c)-C(\kappa;\mathbf s),
\end{equation}
where $C(\kappa;\mathbf s)=\sum_js_jL_j(\kappa;\mathbf s)$. The linear benefit is a special case. At $\omega=1$ the gain is $G_t=\Gamma z_t$, and with $\Gamma=g_A$ equation~\eqref{eq:welfareCES} reduces to equation~\eqref{eq:welfare}. With either benefit, the losses $L_j$ are those of equation~\eqref{eq:Lj}. They already include the earnings loss after reemployment. In the benchmark a reemployed worker counts as one full unit of complementary labor. As a sensitivity, we weight reemployed inflows by $\gamma_j$ to allow for lower effectiveness in complementary work (Table~\ref{tab:scarring}). Since equation~\eqref{eq:gain} compares output at the same effective labor input, this sensitivity changes only the incremental gain attributable to AI; it adds no second direct earnings loss to $C$.

The optimal speed, $\kappa^*$, is the speed that maximizes the net surplus $W$ under the benefit in use. As a reference, Section~\ref{sec:resspeed} also reports how the gross benefit $B$ alone changes with speed. The range extends to the instantaneous limit, $\kappa\to\infty$, in which all exposed jobs are eliminated at once. The gross benefit leaves out the transition loss, but it still reflects the effect of the queue on reemployment.

To compare gains across economies of different size, we use three objects. The \emph{aggregate gains from AI}, $\Gcal$, are the discounted sum of $G_t$. Potential employment, $H$, is the discounted employment that path $c$ would generate without AI. The \emph{gains from AI per potential worker-year}, $\bar{\Gcal}$, are the ratio of the two:
\begin{equation}\label{eq:dividend}
 \Gcal(\kappa;\mathbf s,c)=\int_0^\infty e^{-\beta t}G_t\,dt,\qquad
 H(c)=\int_0^\infty e^{-\beta t}\left[L^N_{\mathrm{dem}}(t;c)+L^E_{\mathrm{dem}}(t;c)\right]dt,\qquad
 \bar{\Gcal}=\frac{\Gcal}{H},
\end{equation}
where $L^E_{\mathrm{dem}}$ is the exposed employment that path $c$ would generate without AI. The aggregate gains equal $\alpha_LB$. Since $H$ does not depend on $\kappa$, $\Gcal$ and $\bar{\Gcal}$ change with speed in the same proportion on a given path. The ratio $\bar{\Gcal}$ measures the gain attributable to AI per year of potential work. It is a different object from output per worker or productivity. Output is normalized to one before AI, and employment is measured relative to its initial level. Therefore $100\times\bar{\Gcal}$ is a percentage of initial annual output per worker.

\subsection{Composition and the marginal loss}\label{sec:composition}

For $s_j>0$, define the marginal loss of group $j$, $M_j$, as the increase in $L_j$, the transition loss per unit of exposure to group $j$, when the speed of adoption rises, holding the composition fixed:
\begin{equation}\label{eq:Mj}
 M_j(\kappa;\mathbf s)=\frac{\nu_Hw_j}{s_j}\left[(1-\gamma_j)R_jD_{j,\kappa}
 +\gamma_j\Ucal_{j,\kappa}+\gamma_jR_jX_{j,\kappa}\right],
\end{equation}
where a subscript $\kappa$ denotes a derivative with respect to $\kappa$, so that $M_j=\partial L_j/\partial\kappa$. When $\lambda=0$, the common queue does not depend on the composition of exposure. The marginal loss is then the same as under pure exposure to group $j$, and we write $M_j(\kappa;\mathbf s)=M_j(\kappa)$. When $\lambda>0$, the common queue also depends on composition. In both cases, the total cost of idleness depends on composition. The reason is that groups differ in the value that each worker leaves idle, $\gamma_jw_j$.

\begin{proposition}\label{prop:composition}
Suppose that the gross benefit is linear, as in equation~\eqref{eq:welfare}, and that there is no job attrition, $\lambda=0$. Suppose also that $W$ is twice continuously differentiable and that $W_{\kappa\kappa}(\kappa^*;\mathbf s)<0$ at an interior optimum $\kappa^*$. If a share $\varepsilon$ of exposure shifts from group $i$ to group $j$, the optimal speed responds as follows:
\begin{equation}
 \frac{d\kappa^*}{d\varepsilon}=\frac{M_j(\kappa^*)-M_i(\kappa^*)}{W_{\kappa\kappa}(\kappa^*;\mathbf s)}.
\end{equation}
Hence shifting exposure from group $i$ to group $j$ lowers the optimal speed if and only if $M_j(\kappa^*)>M_i(\kappa^*)$.
\end{proposition}

The proof is in Appendix~\ref{app:proof}.

With the linear benefit and positive job attrition, the exact local derivative includes an additional term. Let $\mathbf e_j$ be the unit vector of group $j$, and let $\mathbf d=\mathbf e_j-\mathbf e_i$ be the direction of the shift in exposure. For interior compositions and differentiable paths, the derivative is:
\[
 \frac{d\kappa^*}{d\varepsilon}=\frac{M_j-M_i+\sum_k s_k\nabla_{\mathbf s}M_k\cdot\mathbf d}{W_{\kappa\kappa}},
\]
where all terms are evaluated at the mixed optimum. The difference $M_j-M_i$ is the effect of changing the weights of the two groups. The sum is the effect of composition on the marginal losses of all groups through the common queue. We call it the \emph{congestion spillover}. The response of the optimal speed to an older composition of exposure depends on both effects. Section~\ref{sec:resmixed} evaluates it numerically.

\begin{remark}\label{rem:ces}
Proposition~\ref{prop:composition} does not extend to the benefit in equation~\eqref{eq:welfareCES}. With a linear benefit, the marginal benefit of speed, $(g_A/\alpha_L)J_\kappa$, is the same for every composition. With complementary labor, $B$ also depends on $\mathbf s$ through the stocks of reemployed workers, $L^N_{\mathrm{re},j}$. At $\lambda=0$, the response of the optimal speed to the same shift in exposure becomes:
\[
 \frac{d\kappa^*}{d\varepsilon}=\frac{M_j-M_i-\nabla_{\mathbf s}B_\kappa\cdot\mathbf d}{W_{\kappa\kappa}}.
\]
The additional term, $\nabla_{\mathbf s}B_\kappa\cdot\mathbf d$, reflects the horizon of reemployed workers. An older reemployed worker soon retires and adds little lasting complementary labor, whereas a young one adds it for decades. A short horizon therefore has two effects. It lowers the value lost when an older worker is displaced. It also lowers the gain from reallocating that worker. The sign of the effect of composition on $\kappa^*$ then depends on the additional term as well as on the difference between $M_j$ and $M_i$.
\end{remark}

Under the linear benefit, let $g_{A,j}^{\mathrm{crit}}$ be the critical output gain: the gain at which a small change in speed around $\kappa$ leaves the net surplus unchanged. It is:
\begin{equation}\label{eq:frontier}
 g_{A,j}^{\mathrm{crit}}(\kappa,\nu_H)
 =\alpha_L\frac{M_j(\kappa)}{J_\kappa(\kappa)}.
\end{equation}
Equation~\eqref{eq:frontier} defines a frontier. For a given group under pure exposure, or with a composition-independent queue, it gives the output gain at which the marginal net surplus for that group is zero. At a stationary point, $W_{\kappa\kappa}<0$ is sufficient for a strict local maximum. It complements the optima reported below, because $g_A$ and $\nu_H$ are scenario parameters: the frontier can be read for any value of either.

\section{Empirical calibration}\label{sec:empirical}

\subsection{CPS moments}\label{sec:cps}

The sample comes from the January 2024 Displaced Worker Supplement of the CPS \citep{census2024}, the source of the official statistics on worker displacement \citep{bls2024dws}. It covers ages 20--67 and the workers identified by the official displaced-worker recode ($\texttt{PRDISPWK}=1$). Supplement weights are used for point estimates and all 160 successive-difference replicate weights for standard errors. Lost-job earnings are converted to January 2024 dollars using the reported displacement year. Current unemployment is treated as unresolved and therefore excluded from the denominator of exit probabilities. Appendix~\ref{app:empirical} gives the details.

The baseline measure, which we call induced exit, counts workers now out of the labor force who showed attachment to it after displacement: they received unemployment insurance or worked again. It is divided by reemployed workers plus this group. This cross-sectional measure is a proxy for the model's permanent exit; it does not establish that the observed exits are irreversible. Broader measures, based on all workers not in the labor force (NILF), are reported as robustness checks.

Productive value is normalized by mean weekly earnings of employed workers ages 20--67 in the same CPS month, $\bar w=\$1{,}420.07$. Thus $w_j$ is a ratio and losses are measured in average-wage years, that is, in years of average earnings. Table~\ref{tab:moments} reports the moments. They describe outcomes after displacement, and we use them to discipline the parameters of the model; they do not identify the causal effect of displacement. In particular, earnings recovery is measured among those who return to work, not among all displaced workers.

% Table 1, single-age hazards, (ii) at a+0.5, N_a mean (BASELINE). Generated by draft_tables_age_hazards.py; do not edit by hand.
\begin{table}[!htbp]
\centering
\caption{CPS moments used in the calibration}\label{tab:moments}
\begin{tabular}{lccc}
\toprule
 & Young & Prime age & Older\\
\midrule
Pre-displacement weekly earnings, dollars & 1,110 & 1,848 & 1,989\\
Productive value $w_j$ & 0.781 & 1.301 & 1.401\\
Retained share $\gamma_j$ & 0.950 & 0.917 & 0.740\\
Reference exit $\bar x_j$ & 0.039 & 0.064 & 0.183\\
Mean age & 27.65 & 44.13 & 60.08\\
Discounted horizon $R_j$ & 17.56 & 11.40 & 3.64\\
Expected loss $\ell_j$, average-wage years & 1.20 & 2.10 & 2.02\\
Replicate-weight standard error of $\ell_j$ & 0.78 & 0.71 & 0.50\\
\bottomrule
\end{tabular}
\begin{minipage}{.92\textwidth}\footnotesize
Notes: $\ell_j$ uses equation~\eqref{eq:eq5} and the induced-exit definition of Section~\ref{sec:cps}. $R_j$ integrates the CPS single-age retirement hazards $\delta_W(a)$: $R(a)=\int_0^{\max(67-a,0)}e^{-\beta u-\int_0^u\delta_W(a+v)dv}du$, averaged over the reported ages of the bin with employment weights and evaluated at the midpoint $a+0.5$. Standard errors use the 160 replicate weights with $R_j$ held fixed, so they combine sampling variation in earnings, retention, and exit only. The ordering of $\ell_j$ is a pattern in the point estimates, not an established population ranking: the pairwise differences are within sampling error.
\end{minipage}
\end{table}

\begin{figure}[!htbp]
\centering
\includegraphics[width=.91\textwidth]{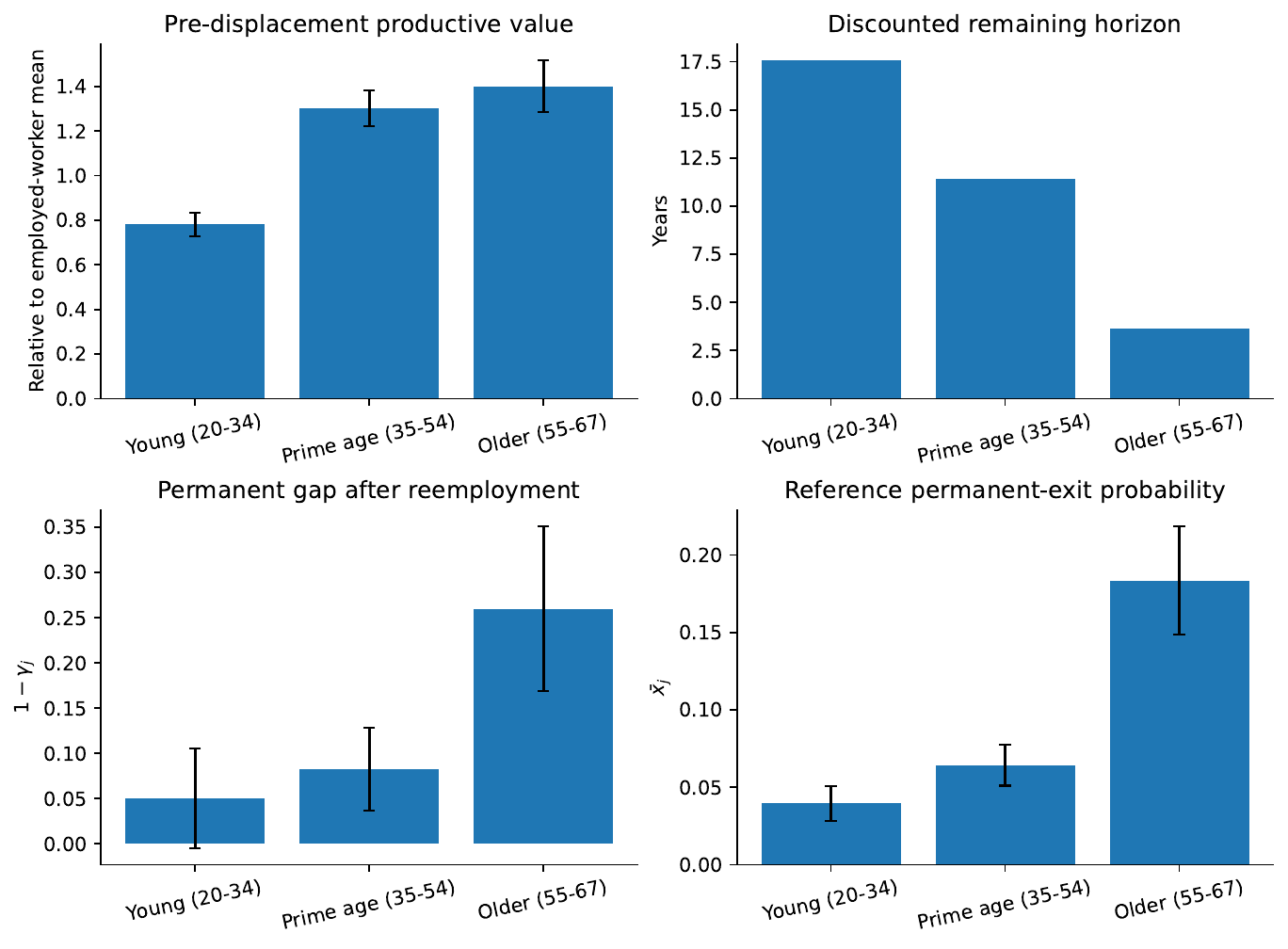}
\caption{Empirical age channels}\label{fig:channels}
\fignotes{Error bars are replicate-weight standard errors where shown. The retirement-adjusted horizon is held fixed.}
\end{figure}

Figure~\ref{fig:channels} shows the four empirical channels separately. Earnings at risk rise with age; the remaining horizon falls; the permanent post-reemployment gap and exit probability both increase.

\subsection{Retirement hazards and exposure composition}

The worker retirement hazard is estimated from the 2010--2024 Basic Monthly CPS files of the Integrated Public Use Microdata Series \citep[IPUMS;][]{ipumscps2025}. Persistent retirement is a transition from employment to reported retirement in the next interview, followed by nonemployment in the third consecutive interview of the same four-month rotation spell. We match validated longitudinal person identifiers and weight the transition by the initial-month final person weight; the monthly hazard is annualized by multiplying by 12. Age-specific hazards are integrated in $R(a)$; $R(a)$ is then averaged within each bin using employment weights. Job attrition uses a single hazard per bin: 0.00276, 0.00875, and 0.14093 per year. The retirement hazard measures short-run transitions into retirement. It does not separately identify permanent exit or job attrition. We use it as a proxy for the end of working life in $R(a)$ and, scaled by $\lambda$, for job attrition.

For mixed exposure we use the 2024 Basic Monthly CPS employed population aged 20--67, weighting each observation by the monthly final person weight and averaging across twelve months. With $N_{ao}$ denoting employment at age $a$ in Census occupation $o$, we set
\[
 s_j=\frac{\sum_{a\in j}\sum_o N_{ao}e_o}{\sum_{a=20}^{67}\sum_o N_{ao}e_o}.
\]
The baseline $e_o$ is the human-annotated exposure rating of \citet{eloundou2024}, which adds direct exposure to large language models and, with half weight, exposure through complementary applications. We aggregate the suboccupations of the Occupational Information Network \citep[O*NET;][]{onet2026} to the detailed 2018 Standard Occupational Classification (SOC) and then to the CPS Census 2018 classification using official crosswalks and equal means across available component codes. Occupations without a rating are treated as missing: they are left out of the calculation instead of being counted as having zero exposure. Rated codes cover 513 of 525 CPS occupations and 98.65 percent of weighted employment. In 37 CPS occupations some SOC components are unrated; the available component mean is used. Excluding all partially covered occupations is an additional sensitivity. The components of a grouped occupation receive equal weights by convention, because the CPS reports employment only for the group. The resulting shares, which we call the reference composition, are $(0.3203,0.4692,0.2105)$; the corresponding shares in total employment are $(0.3342,0.4586,0.2072)$. The indices measure the potential exposure of tasks, not the probability of losing a job. The model uses the exposure-weighted composition as a proxy for how job elimination is distributed across age groups, given its total $\bar\imath$, which is set separately. Robustness uses 2022--2024 employment, a rating of at least 0.5, and the language-modeling version of the AI Occupational Exposure index of \citet{felten2023} (converted from SOC 2010 to 2018; occupational percentiles or the top quartile).

\subsection{Complementary labor and demographic renewal}\label{sec:caldemo}

The initial stock of complementary labor uses the same exposure scores as the composition $\mathbf s$. With $N_{ao}$ now measured as a fraction of total employment at ages 20--67 in the pooled 2022--2024 CPS, non-exposed employment is $L^N(0)=\sum_{a,o}N_{ao}(1-e_o)=0.671$ and its exposed counterpart is $L^E(0)=\sum_{a,o}N_{ao}e_o=0.316$. The remaining 0.013 is in unrated occupations and enters neither. The age composition of $L^N(0)$ is (0.342, 0.450, 0.207), close to that of total employment. Two points help to read these stocks. The scores measure the overlap of tasks with the technology, and we use low overlap as a proxy for complementarity. And $L^E(0)$ describes current exposure, whereas total job elimination, $\bar\imath=0.35$, which follows \citet{levyyeyati2026}, covers the whole transition; the two are set separately, so $L^N(0)$ and $\bar\imath$ need not add up to one.

The passage rates in equation~\eqref{eq:NR} are $\pi_j=(0.0725,0.0447,0.0246)$, from the single-age profile of $L^N(0)$ and the retirement hazards. Together with $\delta_{W,j}$ and $\beta$, they imply that a worker reemployed when young, prime-age, or older supplies 16.9, 13.0, or 4.9 discounted years of complementary labor.\footnote{Let $V_j$ be the expected discounted time that a worker reemployed in group $j$ remains in the stock. Equation~\eqref{eq:NR} implies $V_j=(1+\pi_jV_{j+1})/(\beta+\delta_{W,j}+\pi_j)$, where $V_{j+1}$ is the value for the next age group, equal to zero after age 67. Solving backward, $V=1/(0.04+0.1409+0.0246)=4.9$ for older workers, $(1+0.0447\times4.87)/(0.04+0.0088+0.0447)=13.0$ for prime-age workers, and $(1+0.0725\times13.03)/(0.04+0.0028+0.0725)=16.9$ for young workers.} We set $\mu=1$, so that all redirected cohorts become complementary labor. This is the most favorable case for the supply of $L^N$. Table~\ref{tab:mu_renewal} reports lower values.

Renewal paths apply the observed profile by age to projected population. If $L^N_0(a)$ is the initial stock at age $a$ and $P_c(a,\tau)$ the projected population of that age in calendar year $\tau$,
\begin{equation}\label{eq:demo}
 L^N_{\mathrm{dem}}(t;c)=\sum_{a=20}^{67}L^N_0(a)\frac{P_c(a,2024+t)}{P_c(a,2024)},
\end{equation}
and analogously for $L^E_{\mathrm{dem}}$. The projections are the 2023 National Population Projections of the Census Bureau \citep{census2023proj}, which end in 2100; the last year is held fixed thereafter. These stocks are inferred from projected population and fixed employment rates by age, and assume that immigrants work at the same rates and in the same occupations as residents of their age. The redirected entrants are net flows inferred from these stocks: the entry that each age group needs, after aging and retirement, to reproduce its projected exposed employment. They differ from observed gross hires. A negative value means that more workers age into a group than its projected employment requires, as happens for prime age on the stable path.

The reference is the stable path, in which $L^N_{\mathrm{dem}}$ and $L^E_{\mathrm{dem}}$ are constant. The benchmark for slower renewal is the Census \emph{zero-immigration} series. We use it because it isolates the demographic mechanism. The Census series share assumptions on fertility, mortality, foreign-born emigration, and net native-born migration, and vary foreign-born immigration. When immigration is positive, arrivals from abroad replace part of the missing domestic cohorts, and the path combines two opposite forces. With no foreign-born arrivals, $L^N_{\mathrm{dem}}$ changes because resident cohorts age, retire, and are followed by smaller ones: it falls to 0.91 of its initial level in 2050 and 0.57 in 2100. The series is a counterfactual that measures the strength of the mechanism. It sets foreign-born immigration to zero, not net international migration. Discounted potential employment $H$ is 10.3 percent lower than on the stable path.

\subsection{Adjustment speed and congestion}

The WIOA data \citep{dolwioa2025} contain 84,479 participants and 90,339 training spells. Using first spells, 59,269 completions and 14,109 withdrawals occur over 36,913 person-years, implying
\begin{equation}
 h_0=1.988\quad\text{per year}.
\end{equation}
Age-specific total resolution hazards are 2.035, 1.967, and 1.927. Their proximity supports using one common $h_0$. We use this training-spell hazard as a reference for resolution, not as a measure of adjustment capacity or of resolution in a frictionless labor market. WIOA withdrawals are used only to measure the timing of resolution; the exit probabilities $\bar x_j$ come from the CPS.

\begin{figure}[!htbp]
\centering
\includegraphics[width=.77\textwidth]{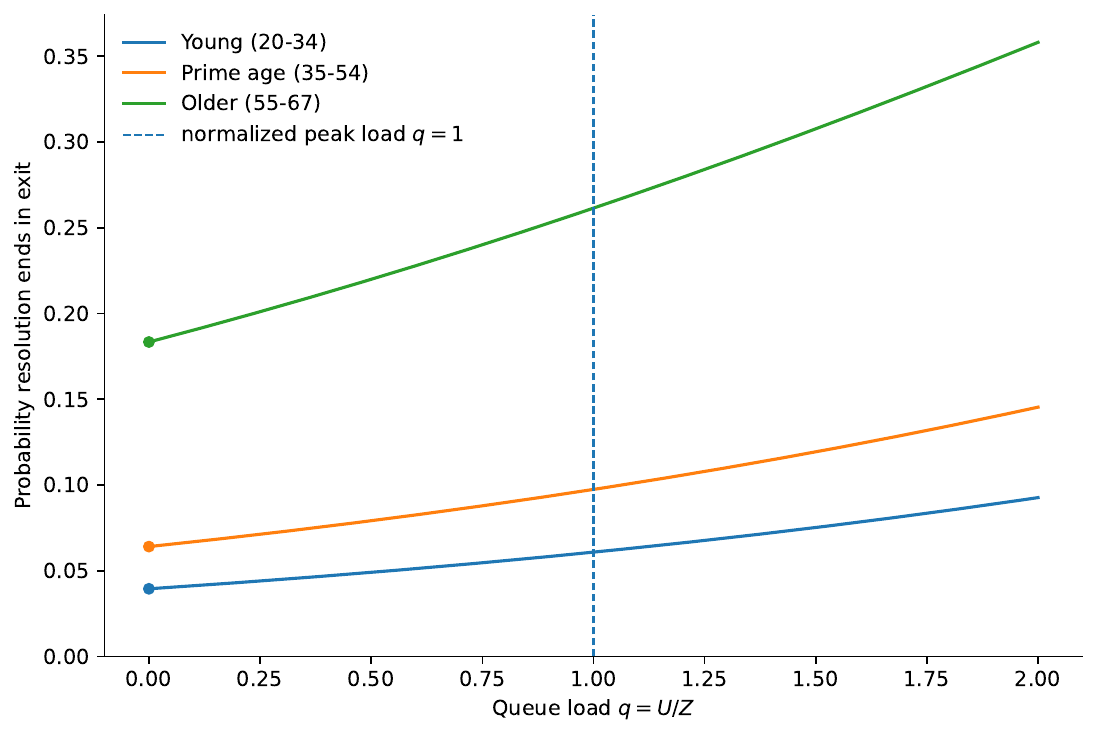}
\caption{Exit probability and queue load}\label{fig:exit}
\fignotes{Exit probability from equation~\eqref{eq:exit} as a function of the common queue load. The points at $q=0$ are the CPS reference rates; $q=1$ is the normalized peak load at the reference speed without job attrition.}
\end{figure}

Capacity is normalized so that peak queue load equals one at $\bar\kappa=0.30$ without job attrition ($\lambda=0$). This gives $Z=0.02649$ in workforce units. This normalization sets the scale of congestion, not a separate estimate of capacity. The benchmark congestion coefficient is $\eta_q=0.455$: at a unit queue load, the odds of exit rise by a factor of $e^{0.455}\simeq1.58$. The CPS does not identify this response or the extent of congestion behind the observed exit rates. Section~\ref{sec:resrob} therefore varies both $Z$ and $\eta_q$. Figure~\ref{fig:exit} plots equation~\eqref{eq:exit} against the queue load. At $q=0$, the exit probability equals the CPS reference rate of each group: 0.039 for young, 0.064 for prime-age, and 0.183 for older workers. At $q=1$, it rises to 0.061, 0.097, and 0.261. The increase is largest in absolute terms for older workers at these reference probabilities.

\subsection{Technology-side scenarios}

The baseline uses $A_0=0.05$, $\bar\imath=0.35$, $\alpha_L=0.60$, and $\beta=0.04$. The initial share $A_0$ is a numerical convention, total job elimination $\bar\imath$ follows \citet{levyyeyati2026}, and $\alpha_L$ is a benchmark income-share normalization. We do not estimate any of the three. Recalibrating $Z$ for alternative $A_0$ values and varying $\alpha_L$ leaves the qualitative ranking below unchanged (Table~\ref{tab:conv_age}). For the scale that converts wage value into output, the benchmark is $\nu_H=1$. The data do not identify this conversion, so we also report $\nu_H=0.5$ and $\nu_H=1.5$ (Table~\ref{tab:limits_nu}).

The output gain is the least identified object in the calibration. We therefore use three scenarios (Table~\ref{tab:benefit}).
\begin{table}[!htbp]
\centering
\caption{Scenarios for the output gain $g_A$}\label{tab:benefit}
\small
\begin{tabular}{lc p{0.56\textwidth}}
\toprule
Scenario & $g_A$ & Interpretation\\
\midrule
Acemoglu adjusted & 0.0053 & Context-adjusted ten-year scenario for total factor productivity \citep{acemoglu2025ai}\\
OECD lower & 0.0407 & Lower ten-year labor-productivity scenario \citep{filippucci2024}\\
OECD upper & 0.0937 & Upper ten-year labor-productivity scenario \citep{filippucci2024}\\
\bottomrule
\end{tabular}
\end{table}
These scenarios are not confidence bounds. Their sources measure different objects, total factor productivity in one case and labor productivity in the other, and do not necessarily net out implementation costs, whereas $g_A$ is defined net of them. If a source reports a gain before those costs, the scenario overstates $g_A$. We read each ten-year figure as the output gain once the transition is complete, and use the scenarios to show how the ranking of compositions depends on the size of the gain. The main text reports the two OECD scenarios; Table~\ref{tab:speed_low} reports the one with lower benefits.

\subsection{Elasticity of substitution and scale of the technology}\label{sec:calces}

The closest evidence on the elasticity between the two aggregate inputs of equation~\eqref{eq:ces} refers to substitution across tasks, and we take it as guidance. \citet{demirer2026} estimate an elasticity of 0.23 in software production, where faster coding raises final output less, because later stages still depend on people. \citet{jonestonetti2026} assume 0.2 in a growth model with weak links, in part on the basis of that estimate, so the two values share a source. Evidence from earlier automation points to weaker complementarity: \citet{humlum2021} estimates 0.49 across production tasks in Danish firms, and \citet{gregory2022} estimate 0.76 across tasks in European regions. We use $\sigma=0.23$ as an illustrative case of strong complementarity and report $\sigma=0.35$ and $\sigma=0.5$ beside it. Table~\ref{tab:sigma_census} covers values from 0.1 to 1. This range is a set of scenarios that spans the estimates above.

The weight of complementary labor, $1-\omega$, is its share of output before AI. We approximate it by $\alpha_LL^N(0)$, which gives $\omega=0.597$. This uses the employment share of non-exposed work in place of its share of the wage bill.

The scale $\Gamma$ is chosen so that the completed transition yields the gain $g_A$ of each scenario along the stable path:
\begin{equation}\label{eq:gamma}
 F(1+\Gamma,n_{\mathrm{ref}})-F(1,n_{\mathrm{ref}})=g_A,\qquad
 n_{\mathrm{ref}}=\frac{L^N(0)+\mu L^E(0)}{L^N(0)}=1.471.
\end{equation}
The value corresponds to the benchmark $\mu=1$. At $n_{\mathrm{ref}}$ all the cohorts that would have held exposed jobs have been redirected, and the workers displaced in the transition have retired. At $\sigma=0.23$, $\Gamma$ is 0.044 under OECD lower and 0.104 under OECD upper. With $\sigma<1$ the gain is bounded as $\Gamma$ grows, because labor becomes the limiting input; the calibrated gains are far from that bound (at most about 16 percent of it).

We calibrate $\Gamma$ once for each scenario and $\sigma$ and hold it fixed across speeds, compositions, renewal paths, and values of $\mu$. Recalibrating it for each path would impose the same final gain everywhere and remove the effect of interest. Because $\Gamma$ changes with $\sigma$, comparisons across elasticities are between technologies that yield the same reference gain.

\section{Quantitative implications}\label{sec:quant}

\subsection{Expected loss per displacement}

\begin{figure}[!htbp]
\centering
\includegraphics[width=.77\textwidth]{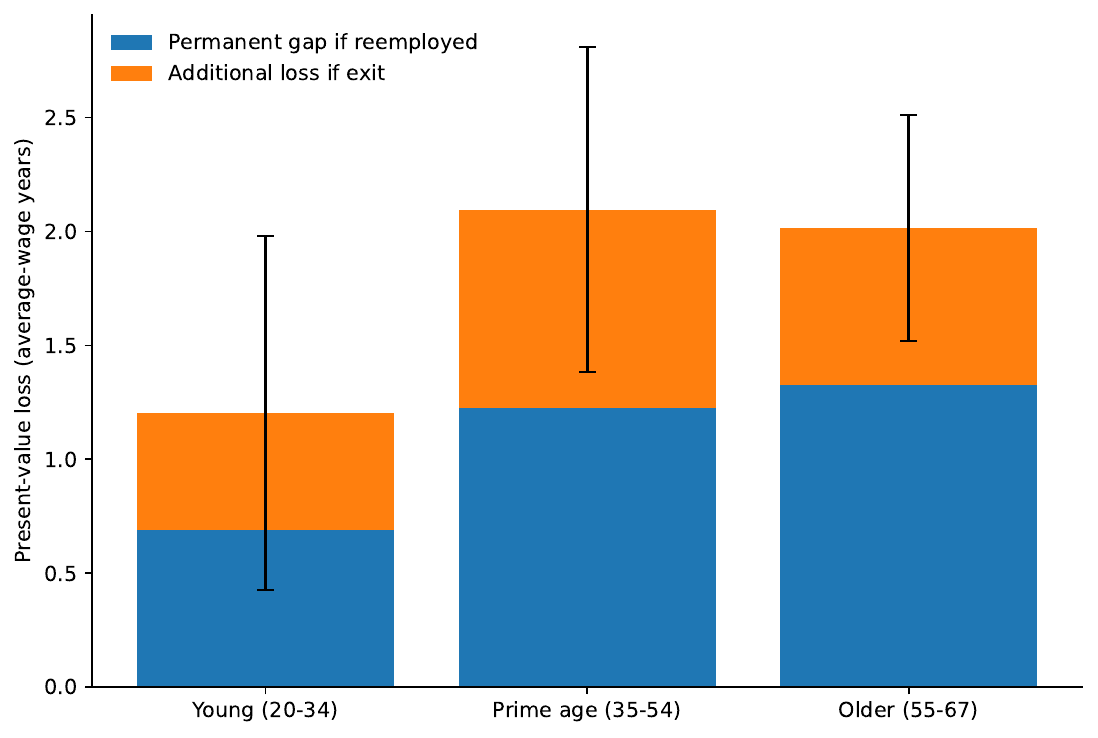}
\caption{Expected present-value loss per displaced worker}\label{fig:totalloss}
\fignotes{Reference environment, equation~\eqref{eq:eq5}. The stacked components are $(1-\gamma_j)w_jR_j$ and $\gamma_j\bar x_jw_jR_j$. Error bars are replicate-weight standard errors of the total.}
\end{figure}

Figure~\ref{fig:totalloss} decomposes equation~\eqref{eq:eq5}. The reemployment component is 0.69, 1.22, and 1.32 average-wage years; the incremental exit component is 0.51, 0.87, and 0.69. Prime age has the largest expected loss point estimate; the older estimate is close and the sampling uncertainty is substantial. The reemployment component is the larger one in every group, and its share is highest among older workers, about two thirds.

\subsection{Marginal loss at the reference speed}

Table~\ref{tab:marginal} decomposes the marginal loss at the reference speed, $\bar\kappa=0.30$.

% Table 3, single-age hazards, (ii) at a+0.5, N_a mean (BASELINE). Generated by draft_tables_age_hazards.py; do not edit by hand.
\begin{table}[!htbp]
\centering
\caption{Marginal loss at the reference speed, $\bar\kappa=0.30$}\label{tab:marginal}
\small
\setlength{\tabcolsep}{4pt}
\begin{tabular}{lrrrrr}
\toprule
 & Reemployment gap & Idle value & Exit & Total $M_j$ & $g_A^{\mathrm{crit}}$\\
\midrule
\multicolumn{6}{l}{\emph{$\lambda=0$}}\\
Young & 0.204 & 0.444 & 0.418 & 1.066 & 0.0303\\
Prime age & 0.362 & 0.715 & 0.688 & 1.765 & 0.0501\\
Older & 0.392 & 0.620 & 0.473 & 1.485 & 0.0422\\
\addlinespace
\multicolumn{6}{l}{\emph{$\lambda=1$}}\\
Young & 0.218 & 0.439 & 0.415 & 1.072 & 0.0304\\
Prime age & 0.442 & 0.690 & 0.679 & 1.811 & 0.0514\\
Older & 0.434 & 0.208 & 0.242 & 0.884 & 0.0251\\
\bottomrule
\end{tabular}
\begin{minipage}{.92\textwidth}\footnotesize
Notes: $\nu_H=1$. The columns are the three terms of equation~\eqref{eq:Mj}; ``Exit'' includes both reference and congestion-induced exit. $g_A^{\mathrm{crit}}$ is the frontier of equation~\eqref{eq:frontier} at $\bar\kappa$. $R_j$ integrates the CPS single-age retirement hazards $\delta_W(a)$: $R(a)=\int_0^{\max(67-a,0)}e^{-\beta u-\int_0^u\delta_W(a+v)dv}du$, averaged over the reported ages of the bin with employment weights and evaluated at the midpoint $a+0.5$. $\lambda$ scales job attrition into the queue, $\delta_{J,j}=\lambda\delta_{W,j}$; $\lambda=0$ means no job attrition.
\end{minipage}
\end{table}

The ranking of marginal losses reflects more than the expected loss per displaced worker, because speed also changes discounting, time in the unresolved queue, and congestion-induced exit. Older workers lose almost as much as prime-age workers per displacement, but going faster costs less when they are the ones exposed: they have few active years left, so an additional exit destroys less value, and less productive value is left idle. At the reference speed and $\lambda=0$, the prime-age marginal loss is 19 percent above that of older exposure. With $\lambda=1$, the marginal loss of older exposure falls below that of young exposure, because retirement absorbs much of the job elimination that falls on the older group.

\begin{figure}[!htbp]
\centering
\includegraphics[width=.77\textwidth]{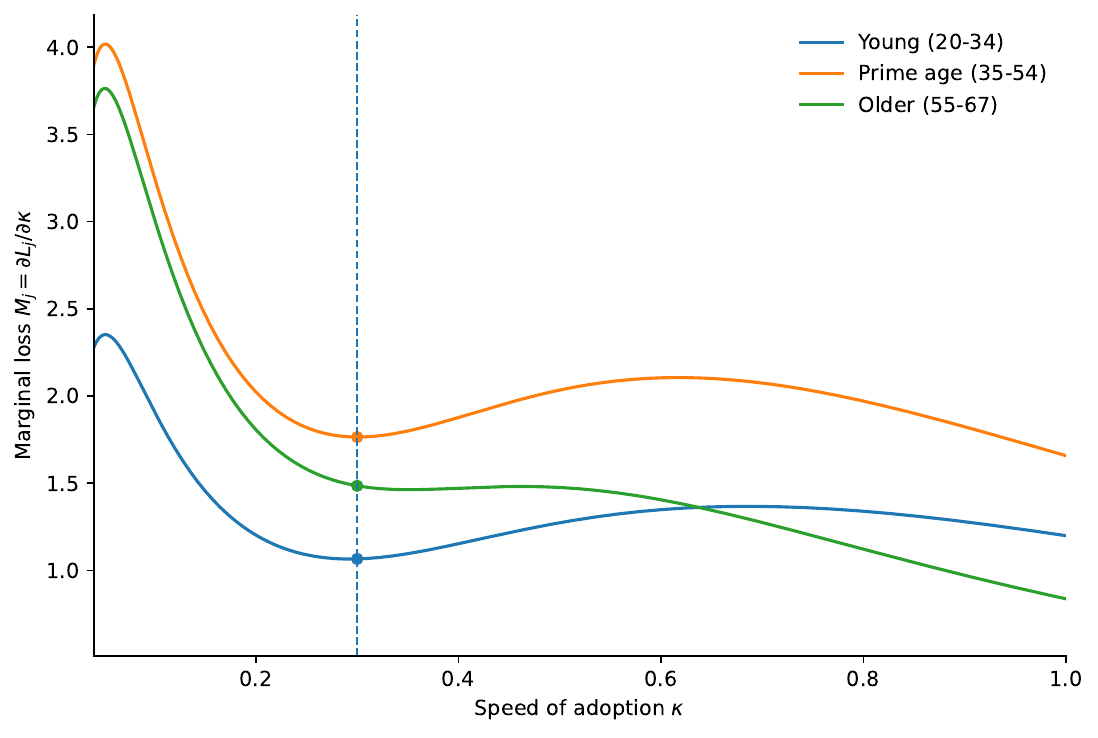}
\caption{Marginal loss by speed of adoption}\label{fig:marginal}
\fignotes{Pure exposure, $\lambda=0$. The curves include the permanent reemployment gap, temporary idle value, and exit components; the last includes both reference and congestion-induced exit. The dashed line marks the reference speed, $\bar\kappa=0.30$.}
\end{figure}

Figure~\ref{fig:marginal} plots the marginal losses over the range of speeds at $\lambda=0$. Prime-age exposure has the highest marginal loss at every speed shown, while the marginal loss of older exposure is above that of young exposure at low and moderate speeds and below it at high speeds.

\subsection{Conditional optimal speeds}

% Generated by draft_speed_tables.py from output_draft_age_hazards; do not edit by hand.
\begin{table}[!htbp]
\centering
\caption{Optimal speed of adoption by age of the exposed, $\nu_H=1$}\label{tab:optima}
\small
\setlength{\tabcolsep}{4pt}
\begin{tabular}{lcccccc}
\toprule
 & \multicolumn{3}{c}{$\lambda=0$} & \multicolumn{3}{c}{$\lambda=1$}\\
\cmidrule(lr){2-4}\cmidrule(lr){5-7}
Scenario & Young & Prime & Older & Young & Prime & Older\\
\midrule
OECD lower & 0.3550 & \textbf{0.2575} & 0.2925 & 0.3575 & \textbf{0.2425} & 0.3975\\
OECD upper & 0.5325 & \textbf{0.4225} & 0.4950 & 0.5350 & \textbf{0.4300} & 0.6450\\
\bottomrule
\end{tabular}
\begin{minipage}{.92\textwidth}\footnotesize
Notes: Bold marks the slowest composition. $R_j$ integrates the CPS single-age retirement hazards $\delta_W(a)$: $R(a)=\int_0^{\max(67-a,0)}e^{-\beta u-\int_0^u\delta_W(a+v)dv}du$, averaged over the reported ages of the bin with employment weights and evaluated at the midpoint $a+0.5$. $\lambda$ scales job attrition into the queue, $\delta_{J,j}=\lambda\delta_{W,j}$. Tables~\ref{tab:speed_lambda} and~\ref{tab:speed_low} report intermediate attrition and the scenario with lower benefits.
\end{minipage}
\end{table}

\begin{figure}[!htbp]
\centering
\includegraphics[width=.83\textwidth]{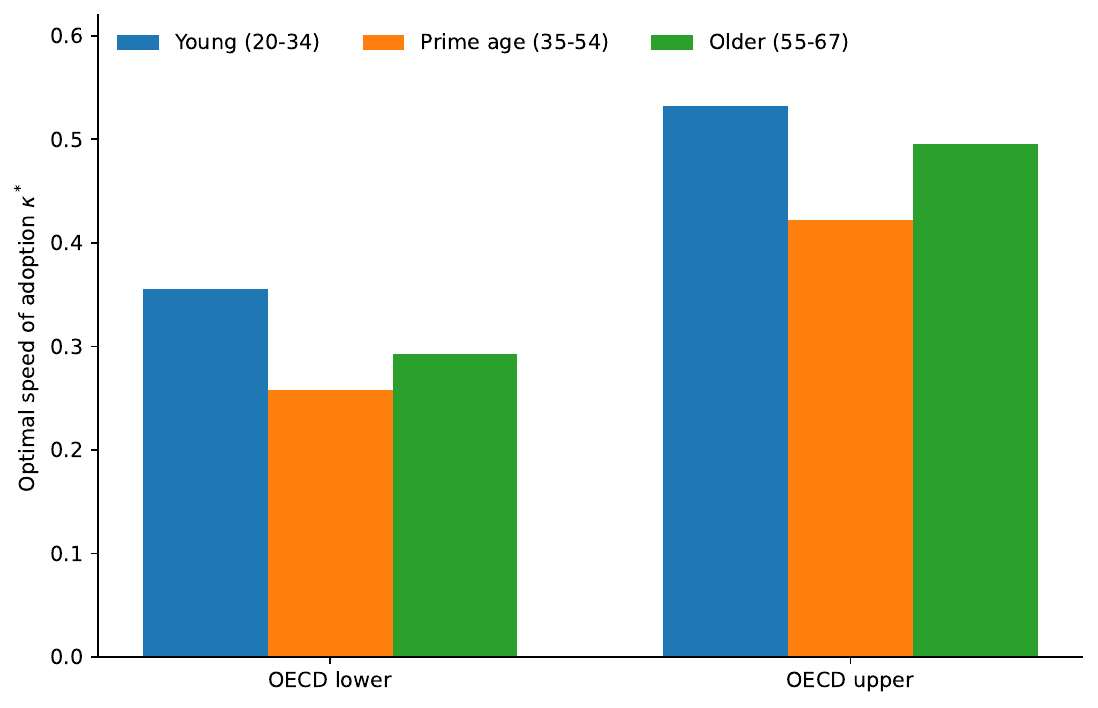}
\caption{Optimal speed of adoption by age of the exposed}\label{fig:optima}
\fignotes{Pure exposure, $\lambda=0$, linear benefit.}
\end{figure}

Table~\ref{tab:optima} and Figure~\ref{fig:optima} report the optimal speeds under the two OECD scenarios. Prime-age exposure warrants the slowest adoption in both, at the benchmark parameters and at each of the eight attrition values examined (Table~\ref{tab:speed_lambda}). The distance between prime-age and older exposure depends on attrition. In the lower scenario it is smallest at $\lambda=0.10$, where the two speeds differ by 0.0125, or 1.1 years in the time from 5 to 95 percent adoption, and it widens at higher attrition. In the upper scenario it is larger at every value of $\lambda$. Without job attrition young exposure is fastest; with full job attrition older exposure becomes fastest in both scenarios. This is consistent with the steep age gradient in retirement. Table~\ref{tab:absorption} reports the share of eliminated jobs that retirement absorbs, so that no worker is displaced. With full job attrition, and at each group's own optimal speed, it is 71 percent for older exposure in OECD lower and 53 percent in OECD upper, against 11 and 6 percent for prime age and about 2 percent for the young. In the reference composition it is 21 and 16 percent. The share is smaller in the upper scenario because adoption is faster.

With lower benefits the optimal transition is very slow or does not take place (Table~\ref{tab:speed_low}). In the Acemoglu adjusted scenario, the planner chooses not to adopt at $\lambda=0$. With positive job attrition positive optima appear. They are small for young and prime-age exposure, and young exposure is the slowest. We therefore base the comparison by age on the OECD scenarios, where every optimum is interior at the benchmark parameters.

\subsection{Robustness}\label{sec:resrob}

Varying $\nu_H$ changes levels (Table~\ref{tab:limits_nu}). At $\nu_H=1.5$ and $\lambda=0$ all three lower-scenario optima are interior (0.2775, 0.1400, 0.1775). Prime age remains slowest in the upper scenario; an exception in the lower scenario occurs at $\nu_H=1.5$ and $\lambda=0.05$, when older exposure is slowest.

The exit definition changes levels, but does not reverse the prime-age ranking in either OECD scenario at any of the attrition values examined (Table~\ref{tab:limits_exit}). At $\lambda=0$, lower-scenario optima are 0.2675, 0.1750, and 0.2825 when exit includes all workers NILF except those who report being retired, and 0.2675, 0.1700, and 0.2550 when it includes all workers NILF. The definitions differ in which nonparticipants count as exits, and the ranking holds under all three. None of them estimates the causal effect of displacement on exit.

Congestion shows the limits of the ranking (Table~\ref{tab:limits_congestion}). At $\lambda=0$ and $\lambda=1$ prime-age exposure remains slowest for every $\eta_q$ examined, from zero to twice the benchmark, and with twice the benchmark it does so at every attrition value. The exceptions arise in OECD lower when congestion is weaker and attrition is intermediate. With $\eta_q=0$ (congestion still slows resolution), older exposure becomes slowest at $\lambda=0.10$--0.25. With half the benchmark coefficient, prime-age and older exposure are within one grid step at $\lambda=0.10$--0.15. Increasing $Z$ by a factor of 1.54, which reduces peak queue load from one to 0.5, makes older exposure slowest at $\lambda=0.15$--0.25; at 0.10 the two are again within one grid step. In OECD upper prime-age exposure is slowest in every one of these cases. Alternative initial adoption shares $A_0\in\{0.02,0.05,0.10\}$ and labor shares $\alpha_L\in\{0.55,0.60,0.65\}$ retain the prime-age ranking in the checked OECD cells (Table~\ref{tab:conv_age}). The constant-hazard horizon also retains it at every attrition value (Table~\ref{tab:constant_hazard}). Optimal speeds are lower than in the benchmark for every group, and the difference is largest for prime-age exposure, between 0.0225 and 0.0450.

The limiting case without congestion is informative: with both resolution and exit independent of queue load, the OECD optima at the two benchmark attrition rates are instantaneous except under older exposure with full job attrition (Table~\ref{tab:no_congestion}). The interior optima in the benchmark thus depend crucially on congestion.

The 160 CPS replicate weights also allow us to assess sampling uncertainty in the age ranking (Table~\ref{tab:cps_optima}). In OECD upper, the paired young-minus-prime and older-minus-prime differences in optimal speed have approximate two-sided 95 percent intervals above zero at both $\lambda=0$ and $\lambda=1$, although the older-minus-prime interval at $\lambda=0$ only narrowly excludes zero. In OECD lower, one of the two differences is not distinguishable from zero at each endpoint. The intervals propagate sampling variation in earnings at risk, retention, and exit, holding the other calibrated parameters fixed. They should not be interpreted as encompassing all uncertainty in the optimal speeds.

The baseline counts only lost productive value. If permanent exit also has a social cost per year of nonparticipation, the marginal loss rises more for prime-age than for older exposure at the reference speed, which reinforces the benchmark difference (Figure~\ref{fig:phiX}).

\subsection{Mixed exposure and congestion}\label{sec:resmixed}

\begin{figure}[!htbp]
\centering
\includegraphics[width=\textwidth]{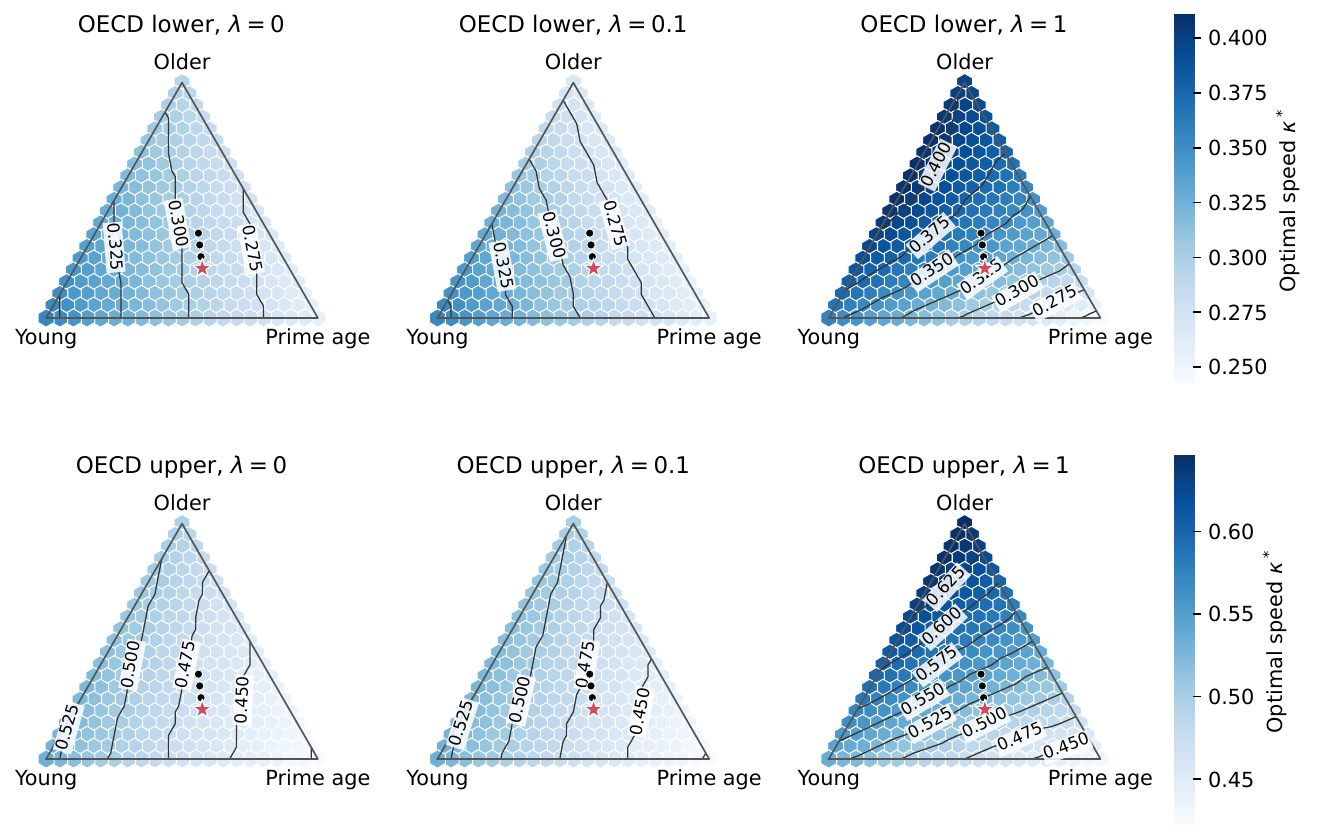}
\caption{Optimal speed of adoption across compositions of exposure}\label{fig:simplex}
\fignotes{Each point is a composition of exposure, on a grid with step 0.05, evaluated with equation~\eqref{eq:welfare}. The star is the reference composition, from the 2024 CPS; the black dots increase older exposure by 5, 10, and 15 percentage points, reducing the other shares proportionally. The color scale is common within each scenario, and contours are drawn every 0.025.}
\end{figure}

We now evaluate equation~\eqref{eq:welfare} for all possible age mixes of exposure, the triangles in Figure~\ref{fig:simplex}. Each vertex is an economy in which only one group is exposed, and the star is the reference composition. In both OECD scenarios the slowest optimum lies at the prime-age vertex. Comparing marginal losses, as in Proposition~\ref{prop:composition}, is only approximate when job attrition is positive, because the exposure of each group also changes the queue faced by the others: this is the congestion spillover of Section~\ref{sec:composition}. With no job attrition, the mixed loss is exactly the weighted sum of the pure losses. With positive attrition, retirement absorbs much of the elimination of older workers' jobs, so fewer of them enter the queue and the other groups face less congestion. At $\lambda=1$, the spillover raises the optimal speed of the reference composition by 0.0225 in OECD lower and 0.0250 in OECD upper, relative to a calculation that adds up the losses of the pure-exposure economies (Table~\ref{tab:mixed_decomposition}). The transition from 5 to 95 percent adoption is then 1.3 and 0.6 years shorter. Prime-age workers account for approximately 55--66 percent of the transition loss at the OECD optima.

\begin{table}[!htbp]
\centering
\caption{Optimal speed under alternative exposure compositions}\label{tab:mixrob}
\small\setlength{\tabcolsep}{4pt}
\begin{tabular}{lcccccc}
\toprule
& \multicolumn{3}{c}{OECD lower} & \multicolumn{3}{c}{OECD upper}\\
\cmidrule(lr){2-4}\cmidrule(lr){5-7}
Exposure measure & $\lambda=0$ & 0.10 & 1 & $\lambda=0$ & 0.10 & 1\\
\midrule
Eloundou rating (reference) & 0.2925 & 0.2900 & 0.3300 & 0.4650 & 0.4675 & 0.5150\\
Eloundou rating, 2022--24 & 0.2925 & 0.2900 & 0.3325 & 0.4650 & 0.4675 & 0.5150\\
Eloundou rating $\geq0.5$ & 0.2950 & 0.2900 & 0.3325 & 0.4650 & 0.4675 & 0.5175\\
Felten LM percentile & 0.2925 & 0.2900 & 0.3300 & 0.4650 & 0.4675 & 0.5150\\
Felten LM top quartile & 0.2900 & 0.2875 & 0.3300 & 0.4625 & 0.4650 & 0.5125\\
Eloundou, full SOC only & 0.2925 & 0.2900 & 0.3300 & 0.4650 & 0.4675 & 0.5150\\
Felten LM, full SOC only & 0.2925 & 0.2900 & 0.3300 & 0.4650 & 0.4675 & 0.5150\\
Total employment & 0.2950 & 0.2900 & 0.3325 & 0.4650 & 0.4675 & 0.5150\\
\bottomrule
\end{tabular}
\begin{minipage}{.96\textwidth}\footnotesize
Notes: All rows use the same $R_j$, capacity and technology parameters. Exposure measures change only the three composition weights. SOC: Standard Occupational Classification; LM: language modeling. The Felten LM index is transformed to occupational percentiles before weighting employment.
\end{minipage}
\end{table}

Alternative exposure measures move the optimal speed by at most 0.0025, less than 0.2 years of transition (Table~\ref{tab:mixrob}). We then consider an older composition of exposure: we shift exposure toward older workers and hold the population, aggregate employment, and the output gain fixed (Table~\ref{tab:ageing}). At $\lambda=1$, increasing the older share by 15 percentage points increases $\kappa^*$ from 0.3300 to 0.3550 under OECD lower and from 0.5150 to 0.5475 under OECD upper, which shortens the transition by 1.3 and 0.7 years. With intermediate attrition in the lower scenario the change can instead be negative, but it is no larger than 0.0025, or 0.2 years, the smallest change that the grid of speeds can detect (Appendix~\ref{app:numerical}); at zero attrition there is no detectable change in that scenario. In the upper scenario the tested increases in older exposure never reduce the optimum. With the higher $Z$, the same 15-point shift reduces the lower-scenario optimum by up to 0.0100 (e.g., from 0.4000 to 0.3900 at $\lambda=0.15$, which lengthens the transition by 0.4 years; Table~\ref{tab:low_congestion_mix}), whereas the upper-scenario effect remains nonnegative. The direction of the effect thus depends on the scenario, because the older share replaces both young and prime exposure and the congestion spillover varies with attrition. A minimum at the prime-age vertex therefore does not imply that the optimal speed changes monotonically along every shift in composition.

\begin{table}[!htbp]
\centering
\caption{Change in optimal speed with an older composition of exposure (units of $\kappa$)}\label{tab:ageing}
\small\setlength{\tabcolsep}{4pt}
\begin{tabular}{lcccccc}
\toprule
& \multicolumn{3}{c}{OECD lower} & \multicolumn{3}{c}{OECD upper}\\
\cmidrule(lr){2-4}\cmidrule(lr){5-7}
$\lambda$ & +5 pp & +10 pp & +15 pp & +5 pp & +10 pp & +15 pp\\
\midrule
0.00 & 0 & 0 & 0 & 0 & +0.0025 & +0.0050\\
0.05 & $-$0.0025 & $-$0.0025 & $-$0.0025 & +0.0025 & +0.0050 & +0.0050\\
0.10 & $-$0.0025 & $-$0.0025 & $-$0.0025 & +0.0025 & +0.0025 & +0.0050\\
0.15 & 0 & $-$0.0025 & $-$0.0025 & +0.0025 & +0.0050 & +0.0075\\
0.20 & $-$0.0025 & $-$0.0025 & $-$0.0025 & +0.0025 & +0.0050 & +0.0075\\
0.25 & 0 & 0 & 0 & +0.0025 & +0.0050 & +0.0075\\
0.50 & +0.0025 & +0.0050 & +0.0075 & +0.0075 & +0.0125 & +0.0175\\
1.00 & +0.0100 & +0.0175 & +0.0250 & +0.0100 & +0.0200 & +0.0325\\
\bottomrule
\end{tabular}
\begin{minipage}{.96\textwidth}\footnotesize
Notes: Change in $\kappa^*$ relative to the reference composition. pp: percentage points. The remaining shares are reduced in proportion to their reference values. Total job elimination and capacity remain fixed.
\end{minipage}
\end{table}

\subsection{Age and speed with complementary labor}\label{sec:resage}

The preceding age results use the linear benefit. Table~\ref{tab:ces_age} repeats the comparison with the benefit of Section~\ref{sec:ces}, on the stable path and with $\lambda=0.5$. Prime-age exposure still warrants the slowest adoption: with $\sigma=0.23$ the optimal speeds of young, prime-age, and older exposure are 0.3700, 0.2625, and 0.3050 in OECD lower and 0.5350, 0.4300, and 0.5325 in OECD upper. The corresponding transitions from 5 to 95 percent adoption last 15.9, 22.4, and 19.3 years, and 11.0, 13.7, and 11.1 years. The optimum is therefore not monotone in age under either benefit.

% Generated by renewal_robustness.py; do not edit by hand.
\begin{table}[!htbp]
\centering
\caption{Optimal speed and gains from AI by age of the exposed, complementary-labor benefit}\label{tab:ces_age}
\small
\setlength{\tabcolsep}{4pt}
\begin{tabular}{llccccc}
\toprule
 &  & \multicolumn{3}{c}{Pure exposure} & \multicolumn{2}{c}{Mixed exposure}\\
\cmidrule(lr){3-5}\cmidrule(lr){6-7}
Scenario & $\sigma$ & Young & Prime & Older & Reference & Older $+10$ pp\\
\midrule
\multicolumn{7}{l}{\emph{Panel A. Optimal speed, $\kappa^*$}}\\
OECD lower & 0.23 & 0.3700 & 0.2625 & 0.3050 & 0.3150 & 0.3175\\
 & Linear & 0.3550 & 0.2500 & 0.3200 & 0.3050 & 0.3100\\
OECD upper & 0.23 & 0.5350 & 0.4300 & 0.5325 & 0.4850 & 0.4950\\
 & Linear & 0.5325 & 0.4250 & 0.5550 & 0.4850 & 0.4975\\
\addlinespace
\multicolumn{7}{l}{\emph{Panel B. Gains from AI per potential worker-year, $100\times\bar{\Gcal}$, at $\bar\kappa=0.30$}}\\
OECD lower & 0.23 & 2.782 & 2.677 & 2.374 & 2.663 & 2.633\\
 & Linear & 2.767 & 2.767 & 2.767 & 2.767 & 2.767\\
OECD upper & 0.23 & 6.431 & 6.170 & 5.430 & 6.136 & 6.061\\
 & Linear & 6.371 & 6.371 & 6.371 & 6.371 & 6.371\\
\bottomrule
\end{tabular}
\begin{minipage}{.96\textwidth}\footnotesize
Notes: Stable path and $\lambda=0.5$. Reference exposure shares (young, prime, older) are 0.3203, 0.4692, 0.2105; ``Older $+10$ pp'' raises the older share by 10 percentage points and reduces the other two in proportion. ``Linear'' is the benefit of the baseline model, $(g_A/\alpha_L)J(\kappa)$, which does not depend on composition. $\Gamma$ is calibrated once for each scenario and held fixed across compositions. The denominator $H$ is the same in every column, because only the age of the exposed changes. $100\times\bar{\Gcal}$ is in percent of initial annual output per worker.
\end{minipage}
\end{table}

Complementarity changes the position of older exposure. Relative to the linear benefit, its optimal speed falls from 0.3200 to 0.3050 in the lower scenario and from 0.5550 to 0.5325 in the upper scenario, which lengthens the transition by 0.9 and 0.4 years, while that of prime-age exposure rises in both scenarios and that of young exposure rises in the lower one. This is the horizon term in Remark~\ref{rem:ces}: reemployed older workers soon retire, so reallocating them adds little lasting complementary labor. The same term appears in levels. At the reference speed, the gains from AI per potential worker-year are 14.6 percent lower under older than under young exposure in OECD lower, and 15.6 percent lower in OECD upper. Only the age of the exposed differs between these economies; the rest of the workforce and its renewal are the same. These falls are larger than those caused by zero immigration in Section~\ref{sec:resgains}, 6.2 and 7.1 percent, because the comparison is extreme: all the exposed workers are young in one economy and older in the other.

Pure exposure isolates the mechanism. In the mixed economy the effects are modest. Raising the older share of exposure by 10 percentage points increases $\kappa^*$ from 0.3150 to 0.3175 in OECD lower and from 0.4850 to 0.4950 in OECD upper, which shortens the transition by 0.15 and 0.25 years. The change in the lower scenario equals one step of the grid of speeds, the smallest that the computation can detect, and should be read as close to zero. The size and sign of this effect depend on how vacated positions are treated. In an extension where renewal also enters the queue, a shift of the same size toward older workers raises $\kappa^*$ by between 0.0225 and 0.0250 if exposed positions contract with the workforce, and changes it by between $-0.0025$ and 0.0025 if they remain available (Table~\ref{tab:factorial}). At the reference speed the shift in the benchmark model lowers the gains from AI per potential worker-year by 1.1 and 1.2 percent.

\subsection{Renewal and speed}\label{sec:resspeed}

We now hold the composition of exposure at its reference value and change the renewal path. Table~\ref{tab:kappa_renewal} compares the stable path with zero immigration. Slower renewal slows the optimal transition, but very little. With $\sigma=0.23$, $\kappa^*$ falls from 0.3150 to 0.3100 in OECD lower and from 0.4850 to 0.4800 in OECD upper. The time from 5 to 95 percent adoption lengthens by 0.30 years in a transition of about 19 years, and by 0.13 years in one of about 12. The change in $\kappa^*$ is also 0.0050 at $\sigma=0.35$ and 0.5. With the linear benefit it is zero by construction, because that benefit does not depend on labor.

% Optimal speed by demographic renewal. Generated by make_tables_v9.py from wp_validacion; labels edited and kappa_B columns dropped for the draft.
\begin{table}[!htbp]
\centering
\caption{Optimal speed and transition length by demographic renewal}\label{tab:kappa_renewal}
\small
\setlength{\tabcolsep}{4pt}
\begin{tabular}{llccccc}
\toprule
 &  & \multicolumn{2}{c}{$\kappa^*$} & \multicolumn{3}{c}{Transition length (years)}\\
\cmidrule(lr){3-4}\cmidrule(lr){5-7}
Scenario & $\sigma$ & Stable & Zero & Stable & Zero & Zero $-$ stable\\
\midrule
OECD lower & 0.23 & 0.3150 & 0.3100 & 18.69 & 19.00 & +0.30\\
 & 0.35 & 0.3125 & 0.3075 & 18.84 & 19.15 & +0.31\\
 & 0.5 & 0.3125 & 0.3075 & 18.84 & 19.15 & +0.31\\
 & Linear & 0.3050 & 0.3050 & 19.31 & 19.31 & 0.00\\
\addlinespace
OECD upper & 0.23 & 0.4850 & 0.4800 & 12.14 & 12.27 & +0.13\\
 & 0.35 & 0.4850 & 0.4800 & 12.14 & 12.27 & +0.13\\
 & 0.5 & 0.4850 & 0.4800 & 12.14 & 12.27 & +0.13\\
 & Linear & 0.4850 & 0.4850 & 12.14 & 12.14 & 0.00\\
\bottomrule
\end{tabular}
\begin{minipage}{.96\textwidth}\footnotesize
Notes: $\kappa^*$ maximizes net surplus $W=B-C$. Reference composition of exposure (young, prime, older: 0.3203, 0.4692, 0.2105) and $\lambda=0.5$. $\Gamma$ is calibrated once for each scenario and $\sigma$ and held fixed across renewal paths and speeds. ``Stable'' keeps the initial age structure of employment; ``Zero'' follows the Census 2023 zero-immigration projection. Transition length is the time from 5 to 95 percent adoption, $2\ln(19)/\kappa^*$. ``Linear'' is the benefit of the baseline model, $(g_A/\alpha_L)J(\kappa)$, which does not depend on renewal.
\end{minipage}
\end{table}

\begin{figure}[!htbp]
\centering
\includegraphics[width=\textwidth]{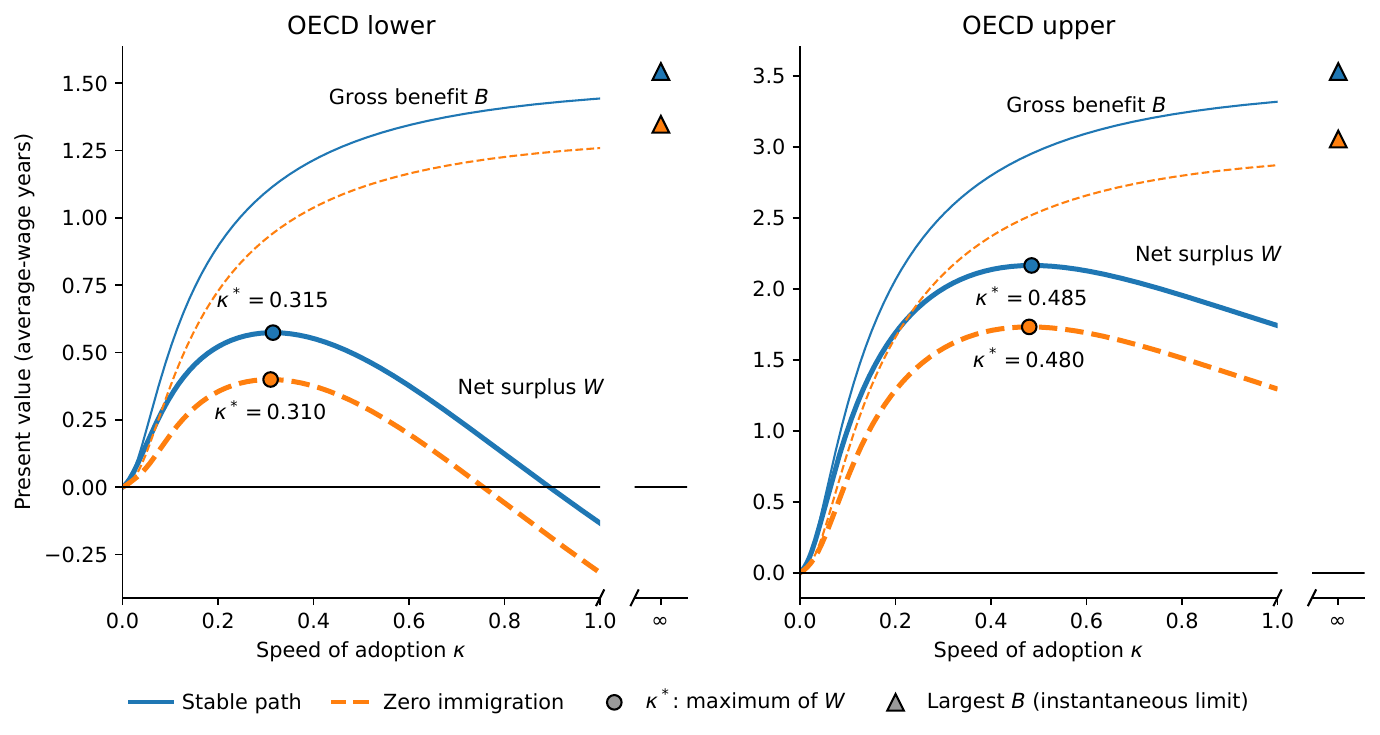}
\caption{Gross benefit and net surplus by speed of adoption and demographic renewal}\label{fig:benefit_surplus}
\fignotes{Thin lines are the gross benefit $B$ and thick lines the net surplus $W=B-C$, with $\sigma=0.23$. Units are average-wage years per worker in the initial workforce; those of Figure~\ref{fig:totalloss} are per displaced worker. Circles mark $\kappa^*$, the maximum of $W$. $B$ rises with speed throughout and is largest when all exposed jobs are eliminated at once, $\kappa\to\infty$ (triangles). Reference composition of exposure, $\lambda=0.5$. Vertical scales differ across panels.}
\end{figure}

Figure~\ref{fig:benefit_surplus} shows the gross benefit and the net surplus. Slower renewal shifts the gross benefit $B$ and the net surplus $W$ down at every positive speed, yet the maximum of $W$ stays in almost the same place. The gross benefit has no interior maximum: it rises with speed over the whole range evaluated, in every scenario and on both paths, and it is largest when all exposed jobs are eliminated at once ($\kappa\to\infty$). This limit implies a queue load far above the calibrated one, so we use it only as a reference: the comparison shows that an interior optimum exists because of the transition loss.

\subsection{Renewal and gains}\label{sec:resgains}

The gains respond much more than the speed. Table~\ref{tab:dividend_renewal} reports the aggregate gains from AI $\Gcal$ and the gains from AI per potential worker-year $\bar{\Gcal}$. At the reference speed $\bar\kappa=0.30$ and $\sigma=0.23$, zero immigration reduces the aggregate gains by 15.9 percent in OECD lower and 16.7 percent in OECD upper. Part of this is scale: discounted potential employment is 10.3 percent lower. The gains from AI per potential worker-year still fall, by 6.2 and 7.1 percent. When each economy adopts at its own $\kappa^*$ the falls are 6.6 and 5.1 percent. This second comparison mixes the effect of renewal with a different adoption path.

% Table 2: aggregate and per-worker dividend by demographic renewal. Generated by make_tables_v9.py from wp_validacion; do not edit by hand.
\begin{table}[!htbp]
\centering
\caption{Gains from AI by demographic renewal}\label{tab:dividend_renewal}
\small
\setlength{\tabcolsep}{4pt}
\begin{tabular}{llcccccc}
\toprule
 &  & \multicolumn{3}{c}{Aggregate, $\Gcal$} & \multicolumn{3}{c}{Per potential worker-year, $100\times\bar{\Gcal}$}\\
\cmidrule(lr){3-5}\cmidrule(lr){6-8}
Scenario & $\sigma$ & Stable & Zero & Change (\%) & Stable & Zero & Change (\%)\\
\midrule
\multicolumn{8}{l}{\emph{Panel A. Reference speed, $\bar\kappa=0.30$}}\\
OECD lower & 0.23 & 0.657 & 0.553 & $-$15.85 & 2.663 & 2.499 & $-$6.16\\
 & 0.35 & 0.660 & 0.573 & $-$13.29 & 2.676 & 2.587 & $-$3.31\\
 & 0.5 & 0.664 & 0.593 & $-$10.72 & 2.692 & 2.680 & $-$0.43\\
OECD upper & 0.23 & 1.514 & 1.262 & $-$16.69 & 6.136 & 5.701 & $-$7.09\\
 & 0.35 & 1.523 & 1.314 & $-$13.70 & 6.171 & 5.938 & $-$3.76\\
 & 0.5 & 1.532 & 1.365 & $-$10.90 & 6.209 & 6.170 & $-$0.64\\
\addlinespace
\multicolumn{8}{l}{\emph{Panel B. Own optimal speed, $\kappa^*$}}\\
OECD lower & 0.23 & 0.670 & 0.562 & $-$16.21 & 2.716 & 2.538 & $-$6.56\\
 & 0.35 & 0.671 & 0.579 & $-$13.74 & 2.720 & 2.616 & $-$3.81\\
 & 0.5 & 0.675 & 0.599 & $-$11.20 & 2.736 & 2.709 & $-$0.97\\
OECD upper & 0.23 & 1.771 & 1.507 & $-$14.92 & 7.178 & 6.811 & $-$5.12\\
 & 0.35 & 1.779 & 1.558 & $-$12.39 & 7.208 & 7.043 & $-$2.30\\
 & 0.5 & 1.787 & 1.609 & $-$9.95 & 7.241 & 7.272 & +0.43\\
\bottomrule
\end{tabular}
\begin{minipage}{.96\textwidth}\footnotesize
Notes: $\Gcal=\int e^{-\beta t}G_t\,dt$ is the discounted gross output gain from AI, in units of annual initial output. $\bar{\Gcal}=\Gcal/H$, where $H$ is discounted potential employment without AI, in units of initial employment (24.68 on the stable path and 22.13 under zero, a difference of $-$10.3 percent). Reference composition of exposure (young, prime, older: 0.3203, 0.4692, 0.2105) and $\lambda=0.5$. $\Gamma$ is calibrated once for each scenario and $\sigma$ and held fixed across renewal paths and speeds. ``Stable'' keeps the initial age structure of employment; ``Zero'' follows the Census 2023 zero-immigration projection. Panel B compares each path at its own $\kappa^*$ (Table~\ref{tab:kappa_renewal}), so adoption paths differ. $100\times\bar{\Gcal}$ is in percent of initial annual output per worker.
\end{minipage}
\end{table}

\begin{figure}[!htbp]
\centering
\includegraphics[width=.77\textwidth]{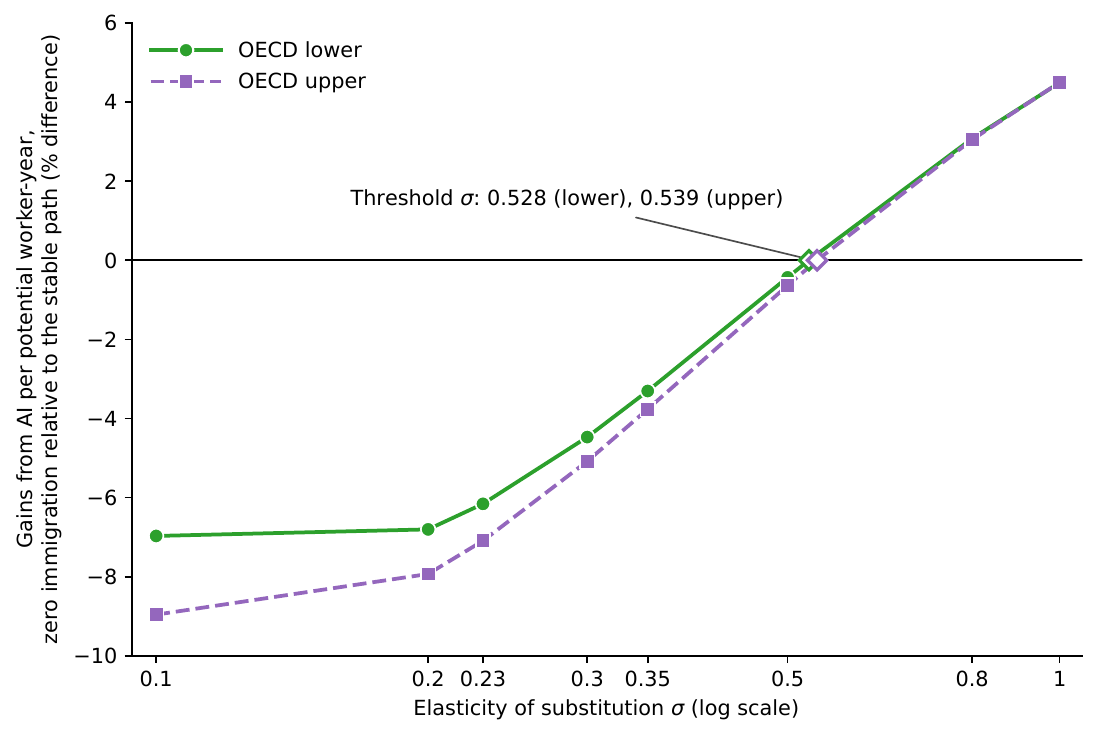}
\caption{Effect of slower renewal on the gains from AI, by elasticity of substitution}\label{fig:dividend_gap}
\fignotes{Percent difference in $\bar{\Gcal}$ between zero immigration and the stable path at $\bar\kappa=0.30$. Filled markers are the elasticities evaluated. Diamonds mark the thresholds at which the gains on the two paths are equal, $\sigma=0.528$ in OECD lower and 0.539 in OECD upper. $\Gamma$ is calibrated for each scenario and $\sigma$ and held fixed across renewal paths. Reference composition of exposure, $\lambda=0.5$.}
\end{figure}

The sign depends on complementarity (Figure~\ref{fig:dividend_gap}). When labor is hard to substitute, the aggregate gains fall more than potential employment, and the gains from AI per potential worker-year decline. When substitution is easier, the aggregate gains fall less than potential employment, and the gains from AI per potential worker-year rise. At $\bar\kappa=0.30$ the two effects balance at $\sigma=0.528$ in OECD lower and 0.539 in OECD upper. These thresholds summarize how the counterfactuals depend on $\sigma$. Near them the sign also depends on the speed at which the economies are compared. At $\sigma=0.5$ in OECD upper, zero immigration lowers $\bar{\Gcal}$ by 0.6 percent at the reference speed and raises it by 0.4 percent at each economy's own $\kappa^*$. For elasticities around 0.5 the effect is therefore close to zero, and its sign depends on the comparison. At $\sigma=0.8$ the gains from AI per potential worker-year are about 3 percent higher under zero immigration at the reference speed.

These gains are incremental output at the same complementary labor input in the two evaluations of the production function; they are not total output differences between paths with and without AI, or changes in GDP per capita or productivity. For comparison, at $\sigma=0.23$ and the same reference speed, the Census low- and middle-immigration series yield gains per potential worker-year within one percent of the stable path in both OECD scenarios (Table~\ref{tab:sigma_census}).

\subsection{Why speed and gains decouple}\label{sec:resdecouple}

\begin{figure}[!htbp]
\centering
\includegraphics[width=\textwidth]{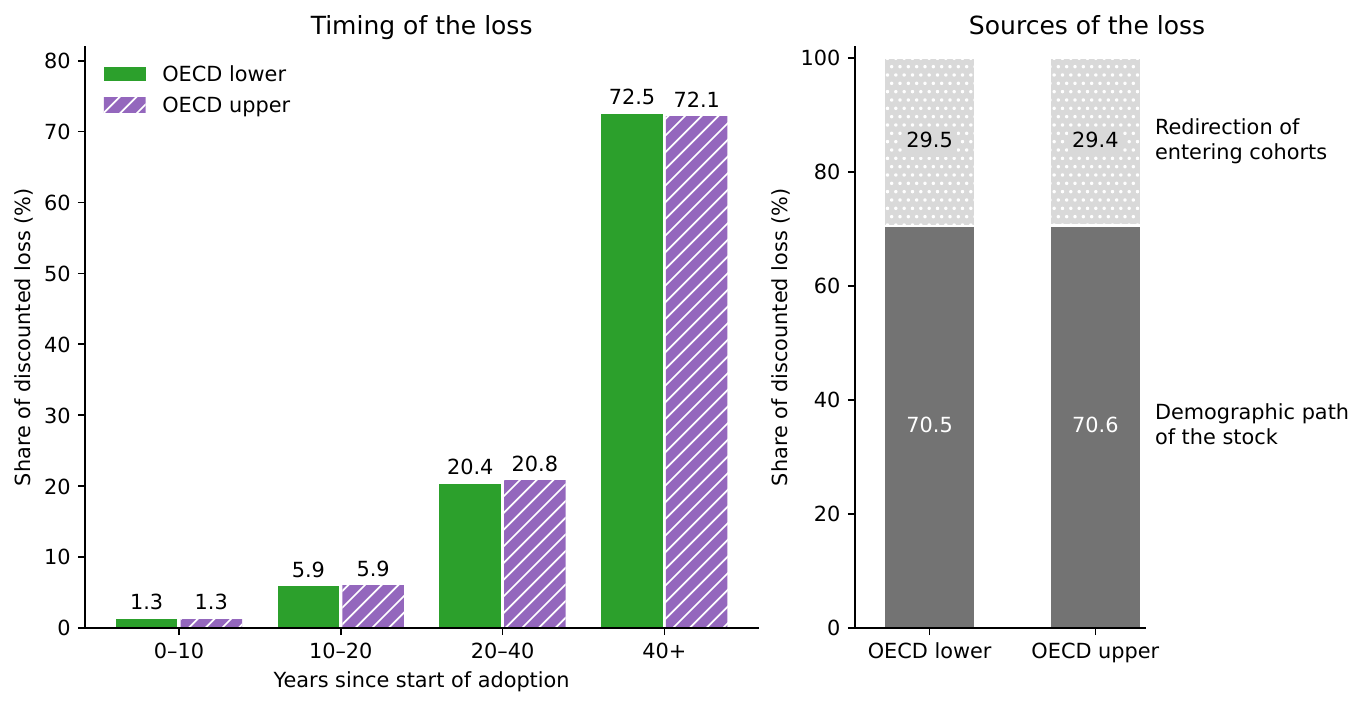}
\caption{Timing and sources of the fall in the aggregate gains from AI}\label{fig:loss_timing}
\fignotes{Fall in $\Gcal$ from the stable path to zero immigration, with $\sigma=0.23$ and $\bar\kappa=0.30$. Left: share of the discounted fall by years since the start of adoption; the last interval runs to the 300-year horizon. Right: Shapley shares of the demographic path of the complementary labor stock, which includes entries and exits, and of the redirection of entering cohorts. Reemployment is identical on the two paths by construction. Reference composition of exposure, $\lambda=0.5$.}
\end{figure}

The main reason is timing. At the reference speed adoption goes from 5 to 95 percent in 19.6 years. Over that period the two paths have similar amounts of complementary labor: after 20 years the stock is 5 percent lower under zero immigration, and after 50 years it is 25 percent lower. With $\sigma=0.23$, about 93 percent of the discounted fall in the aggregate gains occurs after year 20 and about 72 percent after year 40 (Figure~\ref{fig:loss_timing}, left). By then adoption is nearly complete at any speed close to the optimum.

The same result can be read at the margin. Let $\theta$ index a smooth change in the renewal path, holding exposure composition fixed. In the benchmark, renewal affects $B(\kappa,\theta)$ but not $C(\kappa)$.

With twice continuously differentiable functions and an interior optimum satisfying $W_{\kappa\kappa}<0$,
\[
 B_\kappa(\kappa^*,\theta)=C_\kappa(\kappa^*),
 \qquad
 \frac{d\kappa^*}{d\theta}=-\frac{B_{\kappa\theta}}{W_{\kappa\kappa}}.
\]
Thus the response of the optimal speed depends on how renewal changes the marginal benefit of speed, relative to the curvature of the objective, not on how much renewal changes the level of the benefit. For positive speeds, $z_\kappa=tA(1-A)/(1-A_0)$ tends to zero as adoption approaches completion. This limits the direct effect of faster adoption on late gains, although complementary labor itself also depends on the adoption path. Whether the total effect on the marginal benefit is small is a quantitative question.

Let $B'$ and $C'$ be the increments of $B$ and $C$ per unit of $\kappa$, which approximate the derivatives $B_\kappa$ and $C_\kappa$ on an interval close to the optimum: 0.31 to 0.32 in OECD lower and 0.48 to 0.49 in OECD upper. Zero immigration lowers $B'$ from 1.394 to 1.356 in the lower scenario and from 1.524 to 1.485 in the upper scenario, 2.7 and 2.6 percent. The aggregate gains fall by 16 to 17 percent. The marginal loss $C'$, 1.395 and 1.517, is the same on both paths, because the model keeps renewal out of the queue in order to isolate its effect on the gains. Slower renewal thus moves the level of the benefit much more than its slope, and $\kappa^*$ barely changes.

The fall in the gains can also be divided by source. Of the three components of complementary labor, the stock of reemployed workers is the same on both paths. The two paths therefore differ in the other two: the employment in non-exposed jobs that each demographic path generates, and the cohorts redirected from exposed jobs. To measure the contribution of each one, we move it alone from its stable to its zero-immigration path and compute the fall in the gains. The answer depends on which component moves first, so we average over the two orders, which is a Shapley decomposition. The demographic path accounts for 70.5 percent of the fall in OECD lower and 70.6 percent in OECD upper, and the smaller redirected cohorts account for the rest (Figure~\ref{fig:loss_timing}, right). The demographic path combines the effects of fewer entries and of retirements.

The decoupling holds for alternative rates of job attrition and of redirection of entering cohorts. The size of the fall depends on redirection: if no cohorts are redirected to complementary work, the gains from AI per potential worker-year fall by about 10 percent. It also survives allowing renewal to affect the queue itself, when both the benefit and the loss can vary with renewal. Across the two capacity rules and two allocation rules in Table~\ref{tab:factorial}, with $\sigma=0.23$ and $\bar\kappa=0.30$, zero immigration reduces the gains per potential worker-year by 5.7--5.8 percent in OECD lower and about 6.5 percent in OECD upper, while $\kappa^*$ changes by at most 0.0050. The modest response of speed is therefore not solely a consequence of holding the adjustment queue fixed.

\section{Interpretation and policy}\label{sec:policy}

The two demographic margins have different implications for older economies. What matters most for the costs of adjustment, and through them for speed, is the age composition of the workers exposed to a particular displacement wave, which may differ from the age structure of the country. An older economy may therefore warrant faster or slower adoption, depending on who is exposed. What matters most for the long-run gains is the renewal of the labor that complements the technology.

Labor scarcity can act through two distinct channels. The first is induced automation. An aging economy may have stronger incentives to automate because labor is scarce, and firms may direct innovation toward saving labor \citep{acemoglu2022}. This channel pushes toward faster adoption. The second is complementarity, the channel we quantify. When complementary labor is hard to substitute, slower renewal leaves fewer workers to complement the same technology. The gains from AI are then lower, even per potential worker-year, and the optimal speed is slightly lower too. When substitution is easy, the gains per potential worker-year rise. Under strong complementarity the two channels push in opposite directions. The model holds the first one fixed, because it takes the technology as given. Our results therefore measure the second channel alone, and the net effect of scarcity depends on the strength of both.

The second channel has an international implication. If human-AI complementarity is strong, economies with stronger demographic renewal may preserve more of the gains from AI, for the same technology and the same capacity to adjust. This is an inference from counterfactuals calibrated to one economy, and we do not test it across countries.

For policy, the decoupling means that slower renewal, by itself, calls for little change in the speed of adoption. Adopting faster than the optimal speed would raise the gross benefit, but by less than the transition loss it adds. If complementarity is strong, sustaining complementary labor over the following decades could matter more for the gains from AI. Immigration, fertility, and the movement of entering cohorts into work that the technology does not replace are possible responses, on different time scales. Comparing these policies would require modeling their effects and costs, which is outside the scope of the paper.

For the cost of adjustment, policy works through capacity and timing, and leaves total job elimination unchanged. A larger $Z$ lowers queue load at every speed, reduces time spent unresolved, and weakens the congestion effect on exit. Earlier investment in placement, retraining, credential recognition, mobility, and income support that preserves search attachment can therefore support a faster transition, or the same transition at a lower cost.

The empirical decomposition also changes the policy emphasis. Among older workers, about two thirds of the expected loss per displacement comes from poor earnings recovery among those reemployed, although without job attrition the wait for a new job weighs more in the cost of going faster (Table~\ref{tab:marginal}). Policies for this group therefore need to improve earnings after reemployment as well as prevent exit. For prime-age workers, both the productive value retained during adjustment and the remaining horizon make congestion especially costly. A larger share of older workers among the exposed can also make a faster transition less costly, because retirement absorbs part of the elimination of their jobs. This effect is sizable when most of the positions they vacate are left unfilled. When most are refilled it is small, and in the lower scenario it can have the opposite sign.

Ignoring differences in composition has a small cost in most cases. If an economy adopts at the optimal speed of the reference composition instead of its own, it loses at most 0.028 average-wage years per worker in the initial workforce. This is less than 2 percent of its maximum net surplus, except for prime-age exposure in OECD lower with full job attrition, where it is 5.3 percent (Table~\ref{tab:common_speed}). With an older share 10 percentage points higher the loss is about 0.1 percent or less.

The exercise is not a structural estimate of a national optimum. It offers a set of transparent, conditional comparisons. Each one changes a single margin, the age of the exposed workers or the renewal of the workforce, and holds the rest of the economy fixed. The output gain, the elasticity of substitution, the conversion of wages into output, adjustment capacity, and the congestion coefficient are uncertain. We therefore report scenarios for each of them, which shows the range in which each result holds. Prime-age exposure warrants the slowest adoption in the upper OECD scenario throughout the sensitivity exercises with congestion. Eliminating congestion altogether changes the comparison, since virtually all optima then reach the instantaneous limit (Table~\ref{tab:no_congestion}). Under the lower one it does so at the benchmark parameters for every rate of job attrition, and older exposure can take its place when congestion is weaker or the output value of human capital is higher (Tables~\ref{tab:limits_congestion} and~\ref{tab:limits_nu}). In the OECD scenarios, slower renewal lowers the optimal speed by at most 0.0100 across the elasticities, attrition rates, and redirection shares examined, while its effect on the gains per potential worker-year depends on the elasticity of substitution. The frontier in equation~\eqref{eq:frontier} can be used to repeat the comparison by age for other values of the output gain.

\section{Conclusion}\label{sec:conclusion}

Automation is often expected to make up for an aging workforce. Whether it can depends on two demographic margins that answer different questions. The age of the workers exposed today mainly affects the costs of adjustment, and through them the optimal speed of adoption. The renewal of the workforce over the following decades mainly affects the long-run gains from AI and, in the OECD productivity scenarios, leaves the optimal speed almost unchanged. Age also moves the gains when exposure is concentrated in the young or in the old, because reemployed older workers complement the technology for fewer years, but a moderate change in composition has a small effect. No single age statistic is therefore sufficient to determine the desirable speed of adoption or the gains: the speed depends mainly on who is exposed, and the gains on how the workforce renews itself.

On the first margin, the optimal speed is non-monotonic in age. The loss from displacement depends jointly on earnings at risk, earnings retained after reemployment, the probability of permanent exit, time spent unresolved, and the remaining horizon. Per displacement, older workers lose almost as much as prime-age workers. But speeding up the transition costs less when they are the ones exposed, because few active years remain and retirement absorbs part of the job elimination. Prime-age workers combine high earnings with a long horizon. Speeding up adoption is costliest when they are exposed, so their exposure warrants the slowest adoption in both OECD scenarios under the benchmark calibration. The ranking is conditional: in the lower scenario sampling uncertainty is larger relative to the age differences, and when only some of the positions vacated by retirement are left unfilled, older exposure can warrant slower adoption if congestion is weaker or lost human capital is valued more. An older composition of exposure speeds up the optimal transition when most of the positions vacated by retirement are left unfilled. When fewer are, the effect is small and can reverse.

On the second margin, the level of the gains and the optimal speed decouple. When human-AI complementarity is strong, slower renewal reduces the gains from AI, even per potential worker-year, because there is less labor to work alongside the technology. Retirement thus plays two roles: among workers in exposed jobs it can absorb part of the job elimination, whereas among complementary workers it reduces the labor that the technology needs, unless new cohorts replace them. The optimal speed barely moves, because adoption is nearly complete before most of the shortfall in labor arrives. In that case automation contributes less where cohorts are missing. Adopting faster than the optimal speed would not recover the lost gains, because it would add more to the transition loss than to the gross benefit. We measure the fall in the gains in a counterfactual without immigration, relative to a stable workforce; the difference is much smaller under the Census middle projection, which includes immigration. By the same logic, economies with stronger demographic renewal may preserve more of the gains from AI when complementarity is strong, although we do not test this implication across countries.

These results are conditional on scenarios for the productivity gains, the elasticity of substitution, and adjustment capacity. They also rest on two assumptions: renewal leaves the adjustment system unchanged, and the technology is given. The decoupling also holds in an extension that relaxes the first and lets renewal enter the queue, although the effect of an older composition of exposure on the optimal speed then depends on whether vacated positions remain available. Letting the technology respond to demography is a natural next step, because that response could link the two margins that are separate here. A related question for future work is whether immigration and automation, often seen as alternative responses to demographic change, are in fact substitutes: when human-AI complementarity is strong, they need not be.

\section*{Data and code availability}
The replication package contains the model code, processed inputs, numerical outputs, and instructions for reproducing the tables and figures. The underlying CPS and WIOA data and Census projections are available from their respective providers; access to the IPUMS CPS extract is subject to its terms of use. The package documents the data sources and access procedures.

\section*{Declaration of generative AI and AI-assisted technologies in the manuscript preparation process}
ChatGPT was used to assist with editorial revision, coding, and numerical replication checks. The authors are responsible for the content of the manuscript.

\bibliographystyle{chicago}

\appendix
\counterwithin{table}{section}
\counterwithin{figure}{section}
\renewcommand{\theHtable}{app.\thetable}
\renewcommand{\theHfigure}{app.\thefigure}
\section{Proof of Proposition~\ref{prop:composition}}\label{app:proof}
At $\lambda=0$, write exposure shares as $s_i=s_i^0-\varepsilon$, $s_j=s_j^0+\varepsilon$, holding all other shares fixed. From equation~\eqref{eq:welfare},
\[
 W_\kappa=\frac{g_A}{\alpha_L}J_\kappa-(s_i^0-\varepsilon)M_i-(s_j^0+\varepsilon)M_j-\sum_{k\ne i,j}s_kM_k.
\]
At an interior optimum $W_\kappa(\kappa^*,\varepsilon)=0$. Differentiating gives
\[
 W_{\kappa\kappa}\frac{d\kappa^*}{d\varepsilon}+M_i-M_j=0,
\]
which yields the stated formula. Since $W_{\kappa\kappa}<0$, the sign is opposite to $M_j-M_i$.

\section{Empirical construction}\label{app:empirical}

\subsection{CPS sample, weights, and earnings}
The analysis uses civilians ages 20--67 with $\texttt{PRSUPSAT}=2$ and $\texttt{PRDISPWK}=1$. The latter is the official complete displaced-worker recode and excludes seasonal completion, failed self-employment, and separations outside the displaced-worker definition. Point estimates use $\texttt{PWSUPWGT}$. Variances use the 160 supplement replicate weights and the successive-difference formula
\[
 \widehat{\mathrm{Var}}(\hat\theta)=\frac{4}{160}\sum_{r=1}^{160}(\hat\theta_r-\hat\theta_0)^2.
\]
Lost-job weekly earnings are converted from cents and deflated to January 2024 dollars by displacement year. The retained share is the exponentiated weighted mean log ratio of current to real lost-job weekly earnings among workers currently employed with both earnings observed.

The average-wage unit uses employed workers ages 20--67 eligible for the CPS outgoing-rotation earnings questions. Mean $\texttt{PTERNWA}/100$ is calculated with $\texttt{PWORWGT}$, giving $\$1{,}420.07$ per week.

\subsection{Exit and unresolved cases}
Current employment is a resolved successful destination. Current unemployment is unresolved and is excluded from the denominator of the exit probability. Induced exit, the baseline measure, equals current NILF combined with evidence of attachment to the labor force after displacement: receipt of unemployment insurance or subsequent work. The exit probability divides induced exit by reemployment plus induced exit. The broader alternatives use NILF excluding retirement and all NILF, again conditional on resolved destinations.

Recent cohorts are visibly less resolved: the overall current-unemployment share is 5.6 percent for 2021 displacements, 8.1 percent for 2022, and 27.1 percent for 2023. This supports the treatment of current unemployment as censoring. We keep $\bar x_j$ at its observed value and represent the additional exit under a compressed AI wave with equation~\eqref{eq:exit}.

\subsection{WIOA resolution rate}
The WIOA estimate uses first training spells. Completion and withdrawal are treated as resolution events for the purpose of timing only. There are 59,269 completions and 14,109 withdrawals over 36,913.05 person-years, yielding 1.98786 events per person-year. Age-specific estimates are close enough to support a common rate. The probability of labor-force exit is measured separately, with the CPS.

\section{Numerical implementation and invariance checks}\label{app:numerical}
The solver integrates the common queue with a vectorized fourth-order Runge--Kutta method on a 0.05-year grid to 300 years and evaluates $\kappa\in[0,1]$ on a grid with spacing 0.0025, using a shape-preserving cubic interpolant for the interior optimum. The interpolant places the maximum on a grid point, so this spacing is the resolution of the benchmark optimal speeds. The additional no-congestion exercise searches the continuous speed domain, the low-benefit CES exercise uses a local fine grid, and the CPS replication exercise refines the grid optima (Appendices~\ref{app:sens} and~\ref{app:renewal}). For a single-peaked objective, the exact optimum lies within one spacing of the reported one. Two reported optima that differ by two spacings or more are therefore ordered correctly, although the size of the difference carries an error of up to two spacings; a difference of one spacing does not by itself establish which optimum is faster. One spacing changes the time from 5 to 95 percent adoption by about 0.15 years at the OECD lower optima and 0.06 years at the OECD upper optima of the mixed economy. The implementation checks that job elimination integrates to $\bar\imath$ in the infinite-horizon limit for positive speed, forced queue inflows equal resolutions plus terminal stock, and $x_j(0)=\bar x_j$. At $\lambda=0$ the mixed loss nests the weighted pure-exposure loss; at pure vertices the mixed formulation reproduces the pure-exposure results. With positive job attrition, forced displacement integrates to less than total job elimination, because retirement absorbs part of the elimination.

The stock of complementary labor in equation~\eqref{eq:N} is computed on the same time grid. The demographic component interpolates the annual projections with a shape-preserving cubic and holds the last year fixed after 2100. The stocks of redirected cohorts and of reemployed workers follow linear systems for the three age groups, with constant rates of retirement and passage. Each step is solved exactly with a matrix exponential, taking the inflow as linear between grid points. The inflow of redirected cohorts jumps in 2100, where the projection ends, and the step that starts there uses its value after the jump.

The scale $\Gamma$ solves equation~\eqref{eq:gamma} by bracketed root finding, once for each scenario and $\sigma$. When $\sigma<1$ the gain is bounded as $\Gamma$ grows, so the code first verifies that $g_A$ lies below the bound.

The instantaneous limit $\kappa\to\infty$, shown in Figure~\ref{fig:benefit_surplus}, is computed separately, on a 0.025-year grid. All the exposed jobs are eliminated at $t=0$, so $z=1$ from the start and the initial queue load is $q_0=\bar\imath/Z$. Without further inflows, equation~\eqref{eq:queue} implies $q+\ln q=q_0+\ln q_0-h_0t$, which has a closed-form solution in terms of the Lambert function. The benefit and the loss are then integrated as for finite speeds. We compare the limit with finite speeds of up to 40, and the gross benefit is largest in the limit.

\section{Additional sensitivity tables}\label{app:sens}
Tables~\ref{tab:speed_lambda} and~\ref{tab:speed_low} report the optimal speeds for the eight values of $\lambda$ examined. Tables~\ref{tab:limits_nu} to~\ref{tab:limits_congestion} vary the human-capital scale, the exit definition, the congestion coefficient, and adjustment capacity for the same values of $\lambda$. Table~\ref{tab:conv_age} varies the initial adoption and labor shares at $\lambda=0$ and $\lambda=1$. Table~\ref{tab:absorption} reports the share of eliminated jobs absorbed by retirement, and Table~\ref{tab:common_speed} the net surplus lost by adopting at the reference economy's optimal speed. Table~\ref{tab:constant_hazard} uses the constant retirement hazard in the horizon. Tables~\ref{tab:mixed_decomposition} and~\ref{tab:low_congestion_mix} refer to mixed exposure.

% Generated by draft_speed_tables.py from output_draft_age_hazards; do not edit by hand.
\begin{table}[!htbp]
\centering
\caption{Optimal speed by age of the exposed and job attrition, OECD scenarios}\label{tab:speed_lambda}
\small
\setlength{\tabcolsep}{4pt}
\begin{tabular}{lcccccc}
\toprule
 & \multicolumn{3}{c}{OECD lower} & \multicolumn{3}{c}{OECD upper}\\
\cmidrule(lr){2-4}\cmidrule(lr){5-7}
$\lambda$ & Young & Prime & Older & Young & Prime & Older\\
\midrule
0.00 & 0.3550 & \textbf{0.2575} & 0.2925 & 0.5325 & \textbf{0.4225} & 0.4950\\
0.05 & 0.3550 & \textbf{0.2575} & 0.2800 & 0.5325 & \textbf{0.4225} & 0.4950\\
0.10 & 0.3550 & \textbf{0.2550} & 0.2675 & 0.5325 & \textbf{0.4225} & 0.4975\\
0.15 & 0.3550 & \textbf{0.2550} & 0.2700 & 0.5325 & \textbf{0.4250} & 0.5000\\
0.20 & 0.3550 & \textbf{0.2550} & 0.2750 & 0.5325 & \textbf{0.4250} & 0.5050\\
0.25 & 0.3550 & \textbf{0.2525} & 0.2825 & 0.5325 & \textbf{0.4250} & 0.5125\\
0.50 & 0.3550 & \textbf{0.2500} & 0.3200 & 0.5325 & \textbf{0.4250} & 0.5550\\
1.00 & 0.3575 & \textbf{0.2425} & 0.3975 & 0.5350 & \textbf{0.4300} & 0.6450\\
\bottomrule
\end{tabular}
\begin{minipage}{.92\textwidth}\footnotesize
Notes: Pure exposure, linear benefit, and $\nu_H=1$. $\lambda$ scales job attrition into the queue, $\delta_{J,j}=\lambda\delta_{W,j}$. Bold marks the slowest composition.
\end{minipage}
\end{table}

% Generated by draft_speed_tables.py from output_draft_age_hazards; do not edit by hand.
\begin{table}[!htbp]
\centering
\caption{Optimal speed by age of the exposed and job attrition, Acemoglu adjusted scenario}\label{tab:speed_low}
\small
\setlength{\tabcolsep}{4pt}
\begin{tabular}{lccc}
\toprule
$\lambda$ & Young & Prime & Older\\
\midrule
0.00 & 0 & 0 & 0\\
0.05 & \textbf{0.0025$^{\dagger}$} & 0.0075$^{\dagger}$ & 0.0300\\
0.10 & \textbf{0.0050$^{\dagger}$} & 0.0100$^{\dagger}$ & 0.0400\\
0.15 & \textbf{0.0075$^{\dagger}$} & 0.0125$^{\dagger}$ & 0.0500\\
0.20 & \textbf{0.0075$^{\dagger}$} & 0.0150$^{\dagger}$ & 0.0600\\
0.25 & \textbf{0.0100$^{\dagger}$} & 0.0175$^{\dagger}$ & 0.0700\\
0.50 & \textbf{0.0150$^{\dagger}$} & 0.0225 & 0.1100\\
1.00 & \textbf{0.0225} & 0.0325 & 0.1825\\
\bottomrule
\end{tabular}
\begin{minipage}{.92\textwidth}\footnotesize
Notes: Pure exposure, linear benefit, and $\nu_H=1$. $\lambda$ scales job attrition into the queue, $\delta_{J,j}=\lambda\delta_{W,j}$. Zero means that the planner chooses not to adopt the technology. This corner arises only at $\lambda=0$: with $\lambda>0$, any speed $\kappa\le\delta_{J,j}$ displaces no worker, so a slow transition yields benefits at no transition loss. $^{\dagger}$: $0<\kappa^*<0.02$; at these speeds the transition is not complete within the 300-year horizon of the computation, so the values indicate a very slow transition. Bold marks the slowest composition when all three speeds are positive.
\end{minipage}
\end{table}

% Generated by draft_robustness_tables.py from existing outputs; do not edit by hand.
\begin{table}[!htbp]
\centering
\caption{Optimal speed under alternative human-capital scales, by job attrition}\label{tab:limits_nu}
\small
\setlength{\tabcolsep}{4pt}
\begin{tabular}{l*{6}{c}}
\toprule
 & \multicolumn{3}{c}{$\nu_H=0.5$} & \multicolumn{3}{c}{$\nu_H=1.5$}\\
\cmidrule(lr){2-4}\cmidrule(lr){5-7}
$\lambda$ & Young & Prime & Older & Young & Prime & Older\\
\midrule
\multicolumn{7}{l}{\emph{OECD lower}}\\
0.00 & 0.4975 & \textbf{0.3950} & 0.4525 & 0.2775 & \textbf{0.1400} & 0.1775\\
0.05 & 0.4975 & \textbf{0.3950} & 0.4550 & 0.2775 & 0.1375 & \textbf{0.1300}\\
0.10 & 0.4975 & \textbf{0.3950} & 0.4575 & 0.2775 & \textbf{0.1325} & 0.1425\\
0.15 & 0.4975 & \textbf{0.3950} & 0.4575 & 0.2775 & \textbf{0.1300} & 0.1575\\
0.20 & 0.4975 & \textbf{0.3950} & 0.4625 & 0.2775 & \textbf{0.1275} & 0.1700\\
0.25 & 0.4975 & \textbf{0.3950} & 0.4700 & 0.2775 & \textbf{0.1225} & 0.1825\\
0.50 & 0.4975 & \textbf{0.3975} & 0.5125 & 0.2775 & \textbf{0.1025} & 0.2300\\
1.00 & 0.5000 & \textbf{0.4000} & 0.5975 & 0.2775 & \textbf{0.1100} & 0.3125\\
\addlinespace
\multicolumn{7}{l}{\emph{OECD upper}}\\
0.00 & 0.7725 & \textbf{0.6025} & 1.0000$^{\ddagger}$ & 0.4375 & \textbf{0.3425} & 0.3875\\
0.05 & 0.7725 & \textbf{0.6025} & 0.9375 & 0.4400 & \textbf{0.3425} & 0.3875\\
0.10 & 0.7725 & \textbf{0.6025} & 0.8975 & 0.4400 & \textbf{0.3425} & 0.3850\\
0.15 & 0.7725 & \textbf{0.6025} & 0.8750 & 0.4400 & \textbf{0.3425} & 0.3850\\
0.20 & 0.7725 & \textbf{0.6050} & 0.8625 & 0.4400 & \textbf{0.3425} & 0.3900\\
0.25 & 0.7725 & \textbf{0.6050} & 0.8525 & 0.4400 & \textbf{0.3425} & 0.3975\\
0.50 & 0.7750 & \textbf{0.6075} & 0.8725 & 0.4400 & \textbf{0.3425} & 0.4350\\
1.00 & 0.7775 & \textbf{0.6125} & 0.9625 & 0.4425 & \textbf{0.3425} & 0.5150\\
\bottomrule
\end{tabular}
\begin{minipage}{.96\textwidth}\footnotesize
Notes: Pure exposure, linear benefit. The benchmark, $\nu_H=1$, is in Table~\ref{tab:speed_lambda}. $\lambda$ is the share of positions vacated through retirement that are not refilled. Bold marks the slowest composition. $^{\ddagger}$: optimum at the largest speed evaluated, $\kappa=1$. The unrestricted optimum is then at least that high, so the entry is a lower bound.
\end{minipage}
\end{table}

% Generated by draft_robustness_tables.py from existing outputs; do not edit by hand.
\begin{table}[!htbp]
\centering
\caption{Optimal speed under broader exit definitions, by job attrition}\label{tab:limits_exit}
\small
\setlength{\tabcolsep}{4pt}
\begin{tabular}{l*{6}{c}}
\toprule
 & \multicolumn{3}{c}{NILF excluding retirement} & \multicolumn{3}{c}{All NILF}\\
\cmidrule(lr){2-4}\cmidrule(lr){5-7}
$\lambda$ & Young & Prime & Older & Young & Prime & Older\\
\midrule
\multicolumn{7}{l}{\emph{OECD lower}}\\
0.00 & 0.2675 & \textbf{0.1750} & 0.2825 & 0.2675 & \textbf{0.1700} & 0.2550\\
0.05 & 0.2675 & \textbf{0.1725} & 0.2700 & 0.2675 & \textbf{0.1675} & 0.2325\\
0.10 & 0.2675 & \textbf{0.1700} & 0.2550 & 0.2675 & \textbf{0.1675} & 0.2150\\
0.15 & 0.2650 & \textbf{0.1675} & 0.2600 & 0.2650 & \textbf{0.1650} & 0.2200\\
0.20 & 0.2650 & \textbf{0.1650} & 0.2650 & 0.2650 & \textbf{0.1625} & 0.2275\\
0.25 & 0.2650 & \textbf{0.1625} & 0.2700 & 0.2650 & \textbf{0.1600} & 0.2350\\
0.50 & 0.2650 & \textbf{0.1500} & 0.3100 & 0.2650 & \textbf{0.1450} & 0.2775\\
1.00 & 0.2650 & \textbf{0.1375} & 0.3875 & 0.2650 & \textbf{0.1350} & 0.3575\\
\addlinespace
\multicolumn{7}{l}{\emph{OECD upper}}\\
0.00 & 0.4225 & \textbf{0.3600} & 0.4875 & 0.4225 & \textbf{0.3575} & 0.4675\\
0.05 & 0.4225 & \textbf{0.3600} & 0.4875 & 0.4225 & \textbf{0.3575} & 0.4675\\
0.10 & 0.4225 & \textbf{0.3600} & 0.4900 & 0.4225 & \textbf{0.3575} & 0.4650\\
0.15 & 0.4225 & \textbf{0.3600} & 0.4900 & 0.4225 & \textbf{0.3575} & 0.4650\\
0.20 & 0.4225 & \textbf{0.3600} & 0.4950 & 0.4225 & \textbf{0.3575} & 0.4675\\
0.25 & 0.4225 & \textbf{0.3600} & 0.5025 & 0.4225 & \textbf{0.3575} & 0.4725\\
0.50 & 0.4250 & \textbf{0.3600} & 0.5450 & 0.4250 & \textbf{0.3575} & 0.5125\\
1.00 & 0.4250 & \textbf{0.3625} & 0.6350 & 0.4250 & \textbf{0.3600} & 0.5950\\
\bottomrule
\end{tabular}
\begin{minipage}{.96\textwidth}\footnotesize
Notes: Pure exposure, linear benefit, $\nu_H=1$. NILF: not in the labor force. The exit definition changes only $\bar x_j$; $R_j$ is the same under every definition. The benchmark definition, induced exit, is in Table~\ref{tab:speed_lambda}. $\lambda$ is the share of positions vacated through retirement that are not refilled. Bold marks the slowest composition.
\end{minipage}
\end{table}

% Generated by draft_robustness_tables.py from existing outputs; do not edit by hand.
\begin{table}[!htbp]
\centering
\caption{Optimal speed under alternative congestion coefficients and capacity, by job attrition}\label{tab:limits_congestion}
\footnotesize
\setlength{\tabcolsep}{3pt}
\begin{tabular}{l*{12}{c}}
\toprule
 & \multicolumn{3}{c}{$\eta_q=0$} & \multicolumn{3}{c}{$\eta_q=0.2275$} & \multicolumn{3}{c}{$\eta_q=0.91$} & \multicolumn{3}{c}{Higher $Z$}\\
\cmidrule(lr){2-4}\cmidrule(lr){5-7}\cmidrule(lr){8-10}\cmidrule(lr){11-13}
$\lambda$ & Young & Prime & Older & Young & Prime & Older & Young & Prime & Older & Young & Prime & Older\\
\midrule
\multicolumn{13}{l}{\emph{OECD lower}}\\
0.00 & 0.4750 & \textbf{0.3250} & 0.3525 & 0.4075 & \textbf{0.2875} & 0.3200 & 0.2900 & \textbf{0.2125} & 0.2525 & 0.5150 & \textbf{0.3600} & 0.4100\\
0.05 & 0.4750 & \textbf{0.3250} & 0.3375 & 0.4075 & \textbf{0.2875} & 0.3050 & 0.2900 & \textbf{0.2125} & 0.2425 & 0.5150 & \textbf{0.3575} & 0.3875\\
0.10 & 0.4750 & 0.3225 & \textbf{0.3150} & 0.4075 & \textbf{0.2850} & 0.2875 & 0.2900 & \textbf{0.2125} & 0.2375 & 0.5150 & \textbf{0.3550} & 0.3575\\
0.15 & 0.4750 & 0.3225 & \textbf{0.3100} & 0.4075 & \textbf{0.2850} & 0.2875 & 0.2900 & \textbf{0.2125} & 0.2425 & 0.5150 & 0.3550 & \textbf{0.3375}\\
0.20 & 0.4750 & 0.3225 & \textbf{0.3100} & 0.4075 & \textbf{0.2850} & 0.2900 & 0.2900 & \textbf{0.2125} & 0.2500 & 0.5150 & 0.3525 & \textbf{0.3325}\\
0.25 & 0.4750 & 0.3200 & \textbf{0.3125} & 0.4075 & \textbf{0.2825} & 0.2950 & 0.2925 & \textbf{0.2125} & 0.2575 & 0.5150 & 0.3525 & \textbf{0.3325}\\
0.50 & 0.4750 & \textbf{0.3150} & 0.3425 & 0.4075 & \textbf{0.2775} & 0.3300 & 0.2925 & \textbf{0.2100} & 0.3025 & 0.5150 & \textbf{0.3450} & 0.3525\\
1.00 & 0.4725 & \textbf{0.3025} & 0.4125 & 0.4075 & \textbf{0.2675} & 0.4050 & 0.2925 & \textbf{0.2025} & 0.3850 & 0.5125 & \textbf{0.3275} & 0.4175\\
\addlinespace
\multicolumn{13}{l}{\emph{OECD upper}}\\
0.00 & 1.0000$^{\ddagger}$ & \textbf{0.6325} & 0.7225 & 0.7150 & \textbf{0.5000} & 0.5775 & 0.4000 & \textbf{0.3400} & 0.4100 & 0.8475 & \textbf{0.6325} & 0.7525\\
0.05 & 1.0000$^{\ddagger}$ & \textbf{0.6325} & 0.7000 & 0.7150 & \textbf{0.5000} & 0.5725 & 0.4000 & \textbf{0.3400} & 0.4150 & 0.8475 & \textbf{0.6325} & 0.7425\\
0.10 & 1.0000$^{\ddagger}$ & \textbf{0.6325} & 0.6800 & 0.7150 & \textbf{0.5025} & 0.5700 & 0.4000 & \textbf{0.3400} & 0.4200 & 0.8475 & \textbf{0.6325} & 0.7325\\
0.15 & 1.0000$^{\ddagger}$ & \textbf{0.6300} & 0.6675 & 0.7150 & \textbf{0.5025} & 0.5675 & 0.4000 & \textbf{0.3400} & 0.4225 & 0.8475 & \textbf{0.6300} & 0.7250\\
0.20 & 1.0000$^{\ddagger}$ & \textbf{0.6300} & 0.6550 & 0.7150 & \textbf{0.5025} & 0.5650 & 0.4000 & \textbf{0.3400} & 0.4325 & 0.8475 & \textbf{0.6300} & 0.7150\\
0.25 & 1.0000$^{\ddagger}$ & \textbf{0.6275} & 0.6475 & 0.7150 & \textbf{0.5025} & 0.5700 & 0.4000 & \textbf{0.3400} & 0.4425 & 0.8475 & \textbf{0.6300} & 0.7075\\
0.50 & 1.0000$^{\ddagger}$ & \textbf{0.6250} & 0.6700 & 0.7150 & \textbf{0.5025} & 0.6050 & 0.4025 & \textbf{0.3425} & 0.4900 & 0.8475 & \textbf{0.6300} & 0.7200\\
1.00 & 1.0000$^{\ddagger}$ & \textbf{0.6175} & 0.7350 & 0.7125 & \textbf{0.5025} & 0.6875 & 0.4050 & \textbf{0.3475} & 0.5875 & 0.8475 & \textbf{0.6275} & 0.7775\\
\bottomrule
\end{tabular}
\begin{minipage}{.96\textwidth}\footnotesize
Notes: Pure exposure, linear benefit, $\nu_H=1$. The benchmark, $\eta_q=0.455$ and $Z=0.02649$, is in Table~\ref{tab:speed_lambda}. The higher $Z$ is 1.54 times the benchmark and halves the peak queue load at $\bar\kappa=0.30$, with $\eta_q=0.455$. $\lambda$ is the share of positions vacated through retirement that are not refilled. Bold marks the slowest composition. Two speeds that differ by one grid step (0.0025) are not ordered reliably (Appendix~\ref{app:numerical}). $^{\ddagger}$: optimum at the largest speed evaluated, $\kappa=1$.
\end{minipage}
\end{table}

% Appendix table: A0 and alpha_L, single-age hazards, (ii) at a+0.5, N_a mean (BASELINE). Generated by appendix_tables_age_hazards.py; do not edit by hand.
\begin{table}[!htbp]
\centering
\caption{Optimal speed under alternative initial adoption shares and labor shares, $\nu_H=1$}\label{tab:conv_age}
\small
\setlength{\tabcolsep}{3.5pt}
\begin{tabular}{llcccccc}
\toprule
 &  & \multicolumn{3}{c}{$\lambda=0$} & \multicolumn{3}{c}{$\lambda=1$}\\
\cmidrule(lr){3-5}\cmidrule(lr){6-8}
Convention & Scenario & Young & Prime & Older & Young & Prime & Older\\
\midrule
$A_0=0.02$ & OECD lower & 0.3875 & \textbf{0.2800} & 0.3200 & 0.3875 & \textbf{0.2725} & 0.4600\\
 & OECD upper & 0.5900 & \textbf{0.4625} & 0.5575 & 0.5925 & \textbf{0.4700} & 0.7375\\
$A_0=0.05$ & OECD lower & 0.3550 & \textbf{0.2575} & 0.2925 & 0.3575 & \textbf{0.2425} & 0.3975\\
 & OECD upper & 0.5325 & \textbf{0.4225} & 0.4950 & 0.5350 & \textbf{0.4300} & 0.6450\\
$A_0=0.1$ & OECD lower & 0.3275 & \textbf{0.2350} & 0.2675 & 0.3300 & \textbf{0.2200} & 0.3400\\
 & OECD upper & 0.4875 & \textbf{0.3900} & 0.4475 & 0.4900 & \textbf{0.3950} & 0.5650\\
\addlinespace
$\alpha_L=0.55$ & OECD lower & 0.3725 & \textbf{0.2750} & 0.3125 & 0.3725 & \textbf{0.2650} & 0.4200\\
 & OECD upper & 0.5550 & \textbf{0.4425} & 0.5225 & 0.5575 & \textbf{0.4475} & 0.6775\\
$\alpha_L=0.6$ & OECD lower & 0.3550 & \textbf{0.2575} & 0.2925 & 0.3575 & \textbf{0.2425} & 0.3975\\
 & OECD upper & 0.5325 & \textbf{0.4225} & 0.4950 & 0.5350 & \textbf{0.4300} & 0.6450\\
$\alpha_L=0.65$ & OECD lower & 0.3400 & \textbf{0.2375} & 0.2725 & 0.3400 & \textbf{0.2175} & 0.3775\\
 & OECD upper & 0.5125 & \textbf{0.4075} & 0.4700 & 0.5150 & \textbf{0.4125} & 0.6175\\
\bottomrule
\end{tabular}
\begin{minipage}{.95\textwidth}\footnotesize
Notes: Each $A_0$ re-integrates the queue and recalibrates $Z$ to a peak load of one at $\bar\kappa=0.30$; the benchmark is $A_0=0.05$, $\alpha_L=0.60$. $\lambda$ scales job attrition into the queue, $\delta_{J,j}=\lambda\delta_{W,j}$. Bold marks the slowest composition.
\end{minipage}
\end{table}

% Generated by absorption_common_speed.py; do not edit by hand.
\begin{table}[!htbp]
\centering
\caption{Eliminated jobs absorbed by retirement (percent)}\label{tab:absorption}
\small
\setlength{\tabcolsep}{4pt}
\begin{tabular}{l*{12}{c}}
\toprule
 & \multicolumn{4}{c}{$\bar\kappa=0.30$} & \multicolumn{4}{c}{Own $\kappa^*$, OECD lower} & \multicolumn{4}{c}{Own $\kappa^*$, OECD upper}\\
\cmidrule(lr){2-5}\cmidrule(lr){6-9}\cmidrule(lr){10-13}
Exposure \hfill $\lambda=$ & 0.25 & 0.50 & 0.75 & 1.00 & 0.25 & 0.50 & 0.75 & 1.00 & 0.25 & 0.50 & 0.75 & 1.00\\
\midrule
Young & 0.7 & 1.5 & 2.2 & 2.9 & 0.6 & 1.2 & 1.8 & 2.4 & 0.4 & 0.8 & 1.2 & 1.6\\
Prime age & 2.3 & 4.6 & 6.9 & 9.2 & 2.7 & 5.5 & 8.4 & 11.4 & 1.6 & 3.2 & 4.8 & 6.4\\
Older & 33.6 & 55.3 & 70.5 & 81.5 & 35.2 & 53.0 & 63.5 & 70.8 & 21.3 & 35.7 & 45.5 & 52.7\\
\addlinespace
Reference & 8.4 & 14.3 & 18.8 & 22.4 & 8.6 & 14.1 & 18.1 & 21.2 & 5.7 & 9.9 & 13.2 & 15.9\\
\bottomrule
\end{tabular}
\begin{minipage}{.95\textwidth}\footnotesize
Notes: Share of the jobs eliminated by the technology that are vacated through retirement and left unfilled, so that no worker is displaced. The denominator is the total mass of jobs eliminated over the transition. The rest is forced displacement, $\int\Phi^d_j\,dt$. Rows by age are pure exposure; the reference composition is (young, prime, older) = (0.3203, 0.4692, 0.2105). At $\bar\kappa=0.30$ the share does not depend on the benefit scenario. Own $\kappa^*$ is the optimal speed of each composition at that $\lambda$, with the linear benefit. At $\lambda=0$ the share is zero.
\end{minipage}
\end{table}

% Generated by absorption_common_speed.py; do not edit by hand.
\begin{table}[!htbp]
\centering
\caption{Net surplus lost by adopting at the reference economy's optimal speed}\label{tab:common_speed}
\small
\setlength{\tabcolsep}{4pt}
\begin{tabular}{l*{8}{c}}
\toprule
 & \multicolumn{4}{c}{$\lambda=0$} & \multicolumn{4}{c}{$\lambda=1$}\\
\cmidrule(lr){2-5}\cmidrule(lr){6-9}
Exposure & Own $\kappa^*$ & Reference $\kappa^*$ & Loss & Loss (\%) & Own $\kappa^*$ & Reference $\kappa^*$ & Loss & Loss (\%)\\
\midrule
\multicolumn{9}{l}{\textit{OECD lower}}\\
Young & 0.3550 & 0.2925 & 0.0128 & 1.85 & 0.3575 & 0.3300 & 0.0021 & 0.29\\
Prime age & 0.2575 & 0.2925 & 0.0050 & 1.33 & 0.2425 & 0.3300 & 0.0253 & 5.31\\
Older & 0.2925 & 0.2925 & 0.0000 & 0.00 & 0.3975 & 0.3300 & 0.0101 & 0.95\\
Older +10 pp & 0.2925 & 0.2925 & 0.0000 & 0.00 & 0.3475 & 0.3300 & 0.0008 & 0.10\\
\addlinespace
\multicolumn{9}{l}{\textit{OECD upper}}\\
Young & 0.5325 & 0.4650 & 0.0126 & 0.53 & 0.5350 & 0.5150 & 0.0011 & 0.04\\
Prime age & 0.4225 & 0.4650 & 0.0076 & 0.39 & 0.4300 & 0.5150 & 0.0274 & 1.35\\
Older & 0.4950 & 0.4650 & 0.0022 & 0.10 & 0.6450 & 0.5150 & 0.0275 & 0.97\\
Older +10 pp & 0.4675 & 0.4650 & 0.0000 & 0.00 & 0.5350 & 0.5150 & 0.0011 & 0.05\\
\bottomrule
\end{tabular}
\begin{minipage}{.95\textwidth}\footnotesize
Notes: Linear benefit. Loss is $W(\kappa^*)-W(\kappa)$ for the composition in the row, where $\kappa$ is the optimal speed of the reference composition at the same $\lambda$ and scenario. It is in average-wage years per worker in the initial workforce, and as a percentage of $W(\kappa^*)$. Young, prime age, and older are pure exposure. ``Older +10 pp'' raises the older share of the reference composition by 10 percentage points and reduces the other two in proportion.
\end{minipage}
\end{table}

% Generated by draft_robustness_tables.py from existing outputs; do not edit by hand.
\begin{table}[!htbp]
\centering
\caption{Optimal speed with a constant retirement hazard in the horizon, by job attrition}\label{tab:constant_hazard}
\small
\setlength{\tabcolsep}{4pt}
\begin{tabular}{l*{6}{c}}
\toprule
 & \multicolumn{3}{c}{OECD lower} & \multicolumn{3}{c}{OECD upper}\\
\cmidrule(lr){2-4}\cmidrule(lr){5-7}
$\lambda$ & Young & Prime & Older & Young & Prime & Older\\
\midrule
0.00 & 0.3475 & \textbf{0.2275} & 0.2800 & 0.5200 & \textbf{0.4000} & 0.4825\\
0.05 & 0.3475 & \textbf{0.2275} & 0.2650 & 0.5200 & \textbf{0.4000} & 0.4825\\
0.10 & 0.3475 & \textbf{0.2250} & 0.2500 & 0.5200 & \textbf{0.4000} & 0.4850\\
0.15 & 0.3475 & \textbf{0.2250} & 0.2525 & 0.5200 & \textbf{0.4000} & 0.4850\\
0.20 & 0.3475 & \textbf{0.2225} & 0.2600 & 0.5200 & \textbf{0.4000} & 0.4900\\
0.25 & 0.3475 & \textbf{0.2225} & 0.2650 & 0.5200 & \textbf{0.4000} & 0.4975\\
0.50 & 0.3475 & \textbf{0.2150} & 0.3050 & 0.5200 & \textbf{0.4025} & 0.5400\\
1.00 & 0.3475 & \textbf{0.1975} & 0.3825 & 0.5225 & \textbf{0.4050} & 0.6300\\
\bottomrule
\end{tabular}
\begin{minipage}{.96\textwidth}\footnotesize
Notes: Pure exposure, linear benefit, $\nu_H=1$. $R_j$ uses the constant hazard $\delta_{W,j}$ of the age bin, evaluated at the bin's mean age, in place of the single-age hazards of equation~\eqref{eq:horizon}. $\lambda$ is the share of positions vacated through retirement that are not refilled. Bold marks the slowest composition.
\end{minipage}
\end{table}

% Generated by draft_robustness_tables.py from existing outputs; do not edit by hand.
\begin{table}[!htbp]
\centering
\caption{Congestion spillover and prime-age share of the loss, reference composition}\label{tab:mixed_decomposition}
\small
\setlength{\tabcolsep}{4pt}
\begin{tabular}{l*{8}{c}}
\toprule
 & \multicolumn{4}{c}{OECD lower} & \multicolumn{4}{c}{OECD upper}\\
\cmidrule(lr){2-5}\cmidrule(lr){6-9}
$\lambda$ & Without & With & Change & Prime (\%) & Without & With & Change & Prime (\%)\\
\midrule
0.00 & 0.2925 & 0.2925 & 0 & 55.2 & 0.4650 & 0.4650 & 0 & 55.5\\
0.05 & 0.2925 & 0.2925 & 0 & 56.1 & 0.4650 & 0.4650 & 0 & 56.0\\
0.10 & 0.2900 & 0.2900 & 0 & 57.2 & 0.4650 & 0.4675 & +0.0025 & 56.6\\
0.15 & 0.2900 & 0.2900 & 0 & 58.2 & 0.4650 & 0.4675 & +0.0025 & 57.1\\
0.20 & 0.2900 & 0.2925 & +0.0025 & 59.0 & 0.4675 & 0.4700 & +0.0025 & 57.7\\
0.25 & 0.2900 & 0.2925 & +0.0025 & 59.8 & 0.4675 & 0.4725 & +0.0050 & 58.2\\
0.50 & 0.2950 & 0.3050 & +0.0100 & 62.7 & 0.4750 & 0.4850 & +0.0100 & 60.3\\
1.00 & 0.3075 & 0.3300 & +0.0225 & 66.0 & 0.4900 & 0.5150 & +0.0250 & 63.3\\
\bottomrule
\end{tabular}
\begin{minipage}{.96\textwidth}\footnotesize
Notes: Linear benefit, reference composition of exposure. ``With'' is the optimal speed $\kappa^*$ when all groups share one queue. ``Without'' replaces the mixed transition loss with the weighted sum of the pure-exposure losses. The change is the effect of the congestion spillover. ``Prime'' is the prime-age share of the transition loss at $\kappa^*$. $\lambda$ is the share of positions vacated through retirement that are not refilled.
\end{minipage}
\end{table}

% Generated by draft_robustness_tables.py from existing outputs; do not edit by hand.
\begin{table}[!htbp]
\centering
\caption{Older composition of exposure with higher adjustment capacity}\label{tab:low_congestion_mix}
\small
\setlength{\tabcolsep}{4pt}
\begin{tabular}{l*{8}{c}}
\toprule
 & \multicolumn{4}{c}{OECD lower} & \multicolumn{4}{c}{OECD upper}\\
\cmidrule(lr){2-5}\cmidrule(lr){6-9}
$\lambda$ & $\kappa^*$ & +5 pp & +10 pp & +15 pp & $\kappa^*$ & +5 pp & +10 pp & +15 pp\\
\midrule
0.00 & 0.4150 & 0 & 0 & 0 & 0.7075 & +0.0025 & +0.0050 & +0.0075\\
0.05 & 0.4100 & $-$0.0025 & $-$0.0025 & $-$0.0050 & 0.7075 & 0 & +0.0025 & +0.0050\\
0.10 & 0.4050 & $-$0.0025 & $-$0.0050 & $-$0.0075 & 0.7050 & +0.0025 & +0.0050 & +0.0050\\
0.15 & 0.4000 & $-$0.0025 & $-$0.0050 & $-$0.0100 & 0.7050 & 0 & +0.0025 & +0.0025\\
0.20 & 0.4000 & $-$0.0050 & $-$0.0075 & $-$0.0100 & 0.7025 & +0.0025 & +0.0025 & +0.0050\\
0.25 & 0.3975 & $-$0.0025 & $-$0.0050 & $-$0.0100 & 0.7025 & 0 & 0 & +0.0025\\
0.50 & 0.4025 & $-$0.0025 & $-$0.0050 & $-$0.0075 & 0.7075 & +0.0025 & +0.0050 & +0.0050\\
1.00 & 0.4200 & +0.0025 & +0.0050 & +0.0075 & 0.7250 & +0.0075 & +0.0125 & +0.0175\\
\bottomrule
\end{tabular}
\begin{minipage}{.96\textwidth}\footnotesize
Notes: Linear benefit. $Z$ is 1.54 times the benchmark, which halves the peak queue load at $\bar\kappa=0.30$. $\kappa^*$ is the optimal speed of the reference composition; the other columns are its change when the older share rises by 5, 10, or 15 percentage points (pp) and the other shares fall in proportion. $\lambda$ is the share of positions vacated through retirement that are not refilled.
\end{minipage}
\end{table}

Removing congestion entirely, rather than just reducing it, provides a limiting check. With $h(q)=h_0$ and $x_j(q)=\bar x_j$, the discounted accounting implies $\Ucal_j=D_j/(\beta+h_0)$ and $X_j=\bar x_jh_0\Ucal_j$. With no job attrition, $D_j=\bar\imath\beta J$ in a pure exposure economy, and welfare is proportional to $J$. There is no strict interior optimum in this case. With job attrition, slower adoption can still avoid displacement. We integrate the discounted forced flow using $A$ as the integration variable, search speeds beyond the usual grid, and compare with instantaneous adoption. Table~\ref{tab:no_congestion} shows that at $\lambda=0$ and $\lambda=1$ the OECD optima are instantaneous except older exposure with full job attrition: even without congestion it can be worth waiting for retirement to absorb eliminated jobs. This result clarifies the role of congestion in generating the benchmark age ranking.

% Generated by closure_tables.py
\begin{table}[!htbp]
\centering
\caption{Optimal speeds with no congestion}\label{tab:no_congestion}
\small
\setlength{\tabcolsep}{3.5pt}
\begin{tabular}{lcccccc}
\toprule
 & \multicolumn{3}{c}{$\lambda=0$} & \multicolumn{3}{c}{$\lambda=1$}\\
\cmidrule(lr){2-4}\cmidrule(lr){5-7}
Scenario & Young & Prime & Older & Young & Prime & Older\\
\midrule
OECD lower & $\infty$ & $\infty$ & $\infty$ & $\infty$ & $\infty$ & 0.4706\\
OECD upper & $\infty$ & $\infty$ & $\infty$ & $\infty$ & $\infty$ & 2.6297\\
\bottomrule
\end{tabular}
\begin{minipage}{.96\textwidth}\footnotesize
Notes: $h(q)=h_0$ and $x_j(q)=\bar x_j$, with all other parameters unchanged. The linear benefit is used. $\infty$ denotes the instantaneous limit. The continuous-time solution uses discounted forced displacement and searches beyond the benchmark speed grid, including the limit; see text.
\end{minipage}
\end{table}

Table~\ref{tab:cps_optima} propagates sampling uncertainty from the CPS estimates of wages, earnings retention, and exit into the optima using the 160 replicate weights, holding all other calibrated objects fixed. We compute the successive-difference replication standard errors as $[4/160\sum_{r=1}^{160}(\hat\kappa_r-\hat\kappa_0)^2]^{1/2}$ and apply the same expression to paired differences. In both attrition cases, the upper OECD scenario yields positive young-minus-prime and older-minus-prime differences whose approximate two-sided 95 percent intervals exclude zero (only narrowly for older versus prime-age at $\lambda=0$). Under OECD lower, the older-minus-prime interval includes zero at $\lambda=0$ and the young-minus-prime interval includes zero at $\lambda=1$. The prime-age ranking is thus a conditional point-estimate result, not a finding established statistically for every scenario. These intervals cover only CPS sampling uncertainty, not uncertainty in the other calibration inputs.

% Generated by closure_tables.py
\begin{table}[!htbp]
\centering
\caption{Sampling uncertainty in the age-specific optima}\label{tab:cps_optima}
\scriptsize
\setlength{\tabcolsep}{3.5pt}
\begin{tabular}{lcccccc}
\toprule
Scenario & $\lambda$ & Young & Prime & Older & Young $-$ prime & Older $-$ prime\\
\midrule
OECD lower & 0 & 0.356 (0.035) & 0.257 (0.034) & 0.292 (0.024) & 0.099 (0.048) & 0.035 (0.039)\\
OECD lower & 1 & 0.356 (0.038) & 0.241 (0.053) & 0.397 (0.038) & 0.115 (0.064) & 0.156 (0.061)\\
OECD upper & 0 & 0.532 (0.040) & 0.423 (0.022) & 0.494 (0.030) & 0.109 (0.044) & 0.071 (0.036)\\
OECD upper & 1 & 0.535 (0.040) & 0.429 (0.024) & 0.646 (0.037) & 0.106 (0.045) & 0.217 (0.042)\\
\bottomrule
\end{tabular}
\begin{minipage}{.96\textwidth}\footnotesize
Notes: Entries are refined point estimates of $\kappa^*$, with replicate-weight standard errors in parentheses. The 160 CPS replicates jointly vary $w_j,\gamma_j,\bar x_j$; other inputs, including $R_j$, are fixed. Standard errors of differences use paired replicate differences. The full-sample optimum is the center in the CPS successive-difference replication formula. Three young-group replicates have $\gamma_j>1$; these are retained without truncation. A local quadratic interpolation avoids confounding sampling variation with the speed-grid spacing.
\end{minipage}
\end{table}

\section{Demographic renewal: robustness}\label{app:renewal}

Table~\ref{tab:sigma_census} reports every elasticity evaluated and the low-immigration and middle Census series. Under zero immigration the fall in the gains per potential worker-year at the reference speed is largest for strong complementarity and changes sign between $\sigma=0.5$ and $\sigma=0.8$. Because $\Gamma$ is calibrated for each $\sigma$, the rows compare technologies that yield the same reference gain.

The two series with immigration show how far arrivals replace the missing domestic cohorts. In the low series $L^N_{\mathrm{dem}}$ is still at its initial level in 2050 and falls to 0.85 in 2100. In the middle series, the main projection of the Census Bureau, it rises to 1.05 in 2050 and returns to 0.99 in 2100: the workforce ages, but immigration sustains its size. Discounted potential employment $H$ differs from the stable path by $-1.7$ percent in the low series and $+2.6$ percent in the middle series. At $\sigma=0.23$ and $\bar\kappa=0.30$, the gains from AI per potential worker-year are 0.8 percent (OECD lower) and 1.0 percent (OECD upper) below the stable path in the low series, and 0.4 and 0.3 percent below in the middle series, against 6.2 and 7.1 percent with zero immigration. The optimal speed is unchanged or higher by at most 0.0050.

% Appendix table: all elasticities and Census low and middle series. Generated by make_tables_v9.py from wp_validacion; do not edit by hand.
\begin{table}[!htbp]
\centering
\caption{Demographic renewal, all elasticities and Census projection series}\label{tab:sigma_census}
\footnotesize
\setlength{\tabcolsep}{3pt}
\begin{tabular}{lcccccccccccc}
\toprule
 & \multicolumn{4}{c}{$\kappa^*$} & \multicolumn{4}{c}{$100\times\bar{\Gcal}$ at $\bar\kappa=0.30$} & \multicolumn{4}{c}{$100\times\bar{\Gcal}$ at own $\kappa^*$}\\
\cmidrule(lr){2-5}\cmidrule(lr){6-9}\cmidrule(lr){10-13}
 &  &  &  &  &  & \multicolumn{3}{c}{Change (\%)} &  & \multicolumn{3}{c}{Change (\%)}\\
\cmidrule(lr){7-9}\cmidrule(lr){11-13}
$\sigma$ & Stable & Zero & Low & Mid & Stable & Zero & Low & Mid & Stable & Zero & Low & Mid\\
\midrule
\multicolumn{13}{l}{\emph{OECD lower}}\\
0.1 & 0.3125 & 0.3125 & -- & -- & 2.686 & $-$6.97 & -- & -- & 2.730 & $-$6.67 & -- & --\\
0.2 & 0.3150 & 0.3100 & -- & -- & 2.662 & $-$6.80 & -- & -- & 2.715 & $-$7.19 & -- & --\\
0.23 & 0.3150 & 0.3100 & 0.3150 & 0.3175 & 2.663 & $-$6.16 & $-$0.78 & $-$0.44 & 2.716 & $-$6.56 & $-$0.73 & $-$0.15\\
0.3 & 0.3150 & 0.3075 & -- & -- & 2.670 & $-$4.47 & -- & -- & 2.722 & $-$5.25 & -- & --\\
0.35 & 0.3125 & 0.3075 & 0.3150 & 0.3175 & 2.676 & $-$3.31 & $-$0.63 & $-$0.46 & 2.720 & $-$3.81 & $-$0.27 & +0.14\\
0.5 & 0.3125 & 0.3075 & 0.3125 & 0.3150 & 2.692 & $-$0.43 & $-$0.26 & $-$0.74 & 2.736 & $-$0.97 & $-$0.23 & $-$0.44\\
0.8 & 0.3100 & 0.3050 & -- & -- & 2.713 & +3.08 & -- & -- & 2.748 & +2.47 & -- & --\\
1 & 0.3100 & 0.3050 & 0.3100 & 0.3125 & 2.722 & +4.49 & +0.51 & $-$1.42 & 2.757 & +3.87 & +0.53 & $-$1.12\\
\addlinespace
\multicolumn{13}{l}{\emph{OECD upper}}\\
0.1 & 0.4875 & 0.4850 & -- & -- & 6.175 & $-$8.96 & -- & -- & 7.219 & $-$6.22 & -- & --\\
0.2 & 0.4850 & 0.4800 & -- & -- & 6.131 & $-$7.93 & -- & -- & 7.174 & $-$5.80 & -- & --\\
0.23 & 0.4850 & 0.4800 & 0.4875 & 0.4900 & 6.136 & $-$7.09 & $-$0.97 & $-$0.29 & 7.178 & $-$5.12 & $-$0.40 & $-$0.14\\
0.3 & 0.4850 & 0.4800 & -- & -- & 6.156 & $-$5.08 & -- & -- & 7.195 & $-$3.43 & -- & --\\
0.35 & 0.4850 & 0.4800 & 0.4875 & 0.4900 & 6.171 & $-$3.76 & $-$0.72 & $-$0.38 & 7.208 & $-$2.30 & $-$0.18 & $-$0.19\\
0.5 & 0.4850 & 0.4800 & 0.4875 & 0.4900 & 6.209 & $-$0.64 & $-$0.30 & $-$0.71 & 7.241 & +0.43 & +0.17 & $-$0.48\\
0.8 & 0.4850 & 0.4825 & -- & -- & 6.257 & +3.05 & -- & -- & 7.283 & +3.82 & -- & --\\
1 & 0.4850 & 0.4825 & 0.4875 & 0.4875 & 6.276 & +4.50 & +0.51 & $-$1.42 & 7.299 & +5.10 & +0.84 & $-$1.30\\
\bottomrule
\end{tabular}
\begin{minipage}{.96\textwidth}\footnotesize
Notes: Changes are relative to the stable path at the same $\sigma$. Reference composition of exposure (young, prime, older: 0.3203, 0.4692, 0.2105) and $\lambda=0.5$. $\Gamma$ is calibrated once for each scenario and $\sigma$ and held fixed across renewal paths and speeds. Zero, low and mid are the Census 2023 zero-immigration, low-immigration and middle (main) series. $H$, discounted potential employment without AI, differs from the stable path by $-$10.3, $-$1.7 and +2.6 percent, respectively. --: not computed; the low and middle series were run only for $\sigma=0.23$, 0.35, 0.5 and 1. Definitions as in Tables~\ref{tab:kappa_renewal} and~\ref{tab:dividend_renewal}.
\end{minipage}
\end{table}

Table~\ref{tab:lambda_renewal} varies job attrition. A higher $\lambda$ raises the optimal speed on both paths, because fewer workers enter the queue, and leaves the effect of renewal almost unchanged. With $\sigma=0.23$, zero immigration lowers $\kappa^*$ by 0.0050 at $\lambda=0$, 0.5, and 1 in both scenarios, which lengthens the transition by 0.25 to 0.33 years in OECD lower and by 0.11 to 0.14 years in OECD upper. The fall in the gains from AI per potential worker-year at $\bar\kappa=0.30$ ranges from 5.9 to 6.4 percent in OECD lower and from 6.8 to 7.3 percent in OECD upper (Table~\ref{tab:lambda_renewal}).

% Generated by renewal_robustness.py; do not edit by hand.
\begin{table}[!htbp]
\centering
\caption{Demographic renewal under alternative job attrition}\label{tab:lambda_renewal}
\small
\setlength{\tabcolsep}{4pt}
\begin{tabular}{llccccccc}
\toprule
 &  & \multicolumn{2}{c}{$\kappa^*$} & \multicolumn{3}{c}{$100\times\bar{\Gcal}$ at $\bar\kappa=0.30$} & \multicolumn{2}{c}{$100\times\bar{\Gcal}$ at own $\kappa^*$}\\
\cmidrule(lr){3-4}\cmidrule(lr){5-7}\cmidrule(lr){8-9}
$\lambda$ & $\sigma$ & Stable & Zero & Stable & Zero & Change (\%) & Stable & Change (\%)\\
\midrule
\multicolumn{9}{l}{\emph{OECD lower}}\\
0 & 0.23 & 0.3000 & 0.2950 & 2.681 & 2.523 & $-$5.91 & 2.681 & $-$6.64\\
 & 0.5 & 0.3000 & 0.2925 & 2.705 & 2.696 & $-$0.34 & 2.705 & $-$1.43\\
 & Linear & 0.2925 & 0.2925 & 2.767 & 3.086 & +11.52 & 2.741 & +11.52\\
0.5 & 0.23 & 0.3150 & 0.3100 & 2.663 & 2.499 & $-$6.16 & 2.716 & $-$6.56\\
 & 0.5 & 0.3125 & 0.3075 & 2.692 & 2.680 & $-$0.43 & 2.736 & $-$0.97\\
 & Linear & 0.3050 & 0.3050 & 2.767 & 3.086 & +11.52 & 2.784 & +11.52\\
1 & 0.23 & 0.3425 & 0.3375 & 2.649 & 2.481 & $-$6.37 & 2.790 & $-$6.19\\
 & 0.5 & 0.3400 & 0.3325 & 2.681 & 2.667 & $-$0.51 & 2.813 & $-$0.97\\
 & Linear & 0.3300 & 0.3300 & 2.767 & 3.086 & +11.52 & 2.864 & +11.52\\
\addlinespace
\multicolumn{9}{l}{\emph{OECD upper}}\\
0 & 0.23 & 0.4600 & 0.4550 & 6.180 & 5.758 & $-$6.82 & 7.109 & $-$5.20\\
 & 0.5 & 0.4625 & 0.4575 & 6.241 & 6.208 & $-$0.54 & 7.175 & +0.35\\
 & Linear & 0.4650 & 0.4650 & 6.371 & 7.105 & +11.52 & 7.304 & +11.52\\
0.5 & 0.23 & 0.4850 & 0.4800 & 6.136 & 5.701 & $-$7.09 & 7.178 & $-$5.12\\
 & 0.5 & 0.4850 & 0.4800 & 6.209 & 6.170 & $-$0.64 & 7.241 & +0.43\\
 & Linear & 0.4850 & 0.4850 & 6.371 & 7.105 & +11.52 & 7.381 & +11.52\\
1 & 0.23 & 0.5175 & 0.5125 & 6.103 & 5.656 & $-$7.32 & 7.272 & $-$4.97\\
 & 0.5 & 0.5150 & 0.5100 & 6.184 & 6.140 & $-$0.72 & 7.331 & +0.54\\
 & Linear & 0.5150 & 0.5150 & 6.371 & 7.105 & +11.52 & 7.486 & +11.52\\
\bottomrule
\end{tabular}
\begin{minipage}{.96\textwidth}\footnotesize
Notes: Reference composition of exposure. $\lambda=0.5$ is the benchmark of the renewal exercises. Changes are zero immigration relative to the stable path at the same $\lambda$ and $\sigma$. $\Gamma$ is calibrated once for each scenario and $\sigma$ and does not depend on $\lambda$. With the linear benefit the aggregate gains do not depend on renewal, so the change in $\bar{\Gcal}$ only reflects the smaller denominator $H$ under zero immigration ($-$10.3 percent).
\end{minipage}
\end{table}

Table~\ref{tab:mu_renewal} varies the share $\mu$ of redirected cohorts. With less redirection the complementary stock depends more on its own demographic path, and zero immigration reduces the gains by more. Holding the technology fixed, if none of the cohorts that would have entered exposed jobs moves to complementary work ($\mu=0$), the fall in the gains from AI per potential worker-year is 9.9 percent in OECD lower and 10.5 percent in OECD upper (Table~\ref{tab:mu_renewal}). The effect on speed is also somewhat larger: for $\mu$ below one $\kappa^*$ falls by 0.0075 to 0.0100, which lengthens the transition by up to 0.8 years in OECD lower and 0.3 years in OECD upper. The benchmark $\mu=1$ therefore gives the smallest falls among the values examined. The optimal speed on each path is also lower when $\mu$ is lower, because there is less labor to complement the technology.

% Generated by renewal_mu.py; do not edit by hand.
\begin{table}[!htbp]
\centering
\caption{Demographic renewal and the redirection of exposed cohorts}\label{tab:mu_renewal}
\small
\setlength{\tabcolsep}{4pt}
\begin{tabular}{lccccccc}
\toprule
 & \multicolumn{3}{c}{$\kappa^*$} & \multicolumn{3}{c}{$100\times\bar{\Gcal}$ at $\bar\kappa=0.30$} & $\Gcal$ at $\bar\kappa=0.30$\\
\cmidrule(lr){2-4}\cmidrule(lr){5-7}\cmidrule(lr){8-8}
$\mu$ & Stable & Zero & Years & Stable & Zero & Change (\%) & Change (\%)\\
\midrule
\multicolumn{8}{l}{\emph{OECD lower}}\\
0 & 0.2750 & 0.2650 & +0.81 & 2.221 & 2.000 & $-$9.94 & $-$19.25\\
0.25 & 0.2900 & 0.2800 & +0.73 & 2.358 & 2.132 & $-$9.61 & $-$18.94\\
0.5 & 0.3000 & 0.2900 & +0.68 & 2.476 & 2.260 & $-$8.74 & $-$18.17\\
1 & 0.3150 & 0.3100 & +0.30 & 2.663 & 2.499 & $-$6.16 & $-$15.85\\
\addlinespace
\multicolumn{8}{l}{\emph{OECD upper}}\\
0 & 0.4425 & 0.4350 & +0.23 & 5.057 & 4.527 & $-$10.47 & $-$19.72\\
0.25 & 0.4575 & 0.4475 & +0.29 & 5.387 & 4.833 & $-$10.28 & $-$19.55\\
0.5 & 0.4675 & 0.4600 & +0.21 & 5.675 & 5.134 & $-$9.54 & $-$18.88\\
1 & 0.4850 & 0.4800 & +0.13 & 6.136 & 5.701 & $-$7.09 & $-$16.69\\
\bottomrule
\end{tabular}
\begin{minipage}{.96\textwidth}\footnotesize
Notes: $\mu$ is the fraction of the cohorts that would have entered exposed jobs, once those jobs are eliminated, that moves to complementary work; $\mu=1$ is the benchmark. $\sigma=0.23$, $\lambda=0.5$, and the reference composition of exposure. Years is the change in the time from 5 to 95 percent adoption, zero immigration minus stable path. Changes in the last two blocks are zero immigration relative to the stable path at the same $\mu$. $\Gamma$ is held at the value calibrated with $\mu=1$ for each scenario, so rows differ only in the supply of complementary labor. If $\Gamma$ is instead recalibrated for each $\mu$ with equation~\eqref{eq:gamma}, so that rows share the reference gain, the gains from AI per potential worker-year at $\mu=0$ fall by 10.2 percent in OECD lower and 11.1 percent in OECD upper, and $\kappa^*$ falls by 0.0050 to 0.0100 across rows. $H$ does not depend on $\mu$.
\end{minipage}
\end{table}

Table~\ref{tab:factorial} relaxes the assumption that renewal does not enter the queue. In this extension the exposed and complementary stocks evolve jointly: cohorts enter, age, and retire in both, and technology limits exposed employment. Two capacity rules set that limit. Under the \emph{demographic} rule, the ceiling is the exposed employment that the demographic path would generate without AI, multiplied by $1-z(t;\kappa)$, so positions contract with the workforce. Under the \emph{fixed} rule, the ceiling is never based on less than the initial mass $\bar\imath$, so positions vacated by a shrinking workforce remain available until the technology eliminates them. Entrants above the ceiling move to complementary work. Two allocation rules distribute them by age: in proportion to the jobs that retirement absorbs in each group, or in proportion to hires.

The decoupling holds under both capacity rules. With $\sigma=0.23$, zero immigration lowers the gains from AI per potential worker-year by 5.7 to 5.8 percent in OECD lower and by about 6.5 percent in OECD upper, while $\kappa^*$ falls by at most 0.0050 across the time steps tried. The effect of an older composition on speed, by contrast, depends on the capacity rule. Raising the initial older share by 10 percentage points increases $\kappa^*$ by 0.0225 to 0.0250 under the demographic rule. Under the fixed rule the change is $-0.0025$ or zero in OECD lower and 0.0025 in OECD upper. The allocation rule matters little. An older composition therefore supports a sizable increase in speed when the positions it vacates are not refilled, and little or none when they are.

% Generated by factorial_table.py; do not edit by hand.
\begin{table}[!htbp]
\centering
\caption{Demographic renewal and older exposure when renewal enters the queue}\label{tab:factorial}
\small
\setlength{\tabcolsep}{4pt}
\begin{tabular}{llccccc}
\toprule
 & & \multicolumn{3}{c}{Slower renewal} & \multicolumn{2}{c}{Older $+10$ pp}\\
\cmidrule(lr){3-5}\cmidrule(lr){6-7}
Capacity rule & Allocation rule & $\kappa^*$, stable & $\kappa^*$, zero & $\bar{\Gcal}$ (\%) & $\kappa^*$ & Change\\
\midrule
\multicolumn{7}{l}{\textit{OECD lower}}\\
Benchmark model & -- & 0.3150 & 0.3100 & $-$6.16 & 0.3175 & +0.0025\\
Demographic & Absorption & 0.3150 & 0.3125 & $-$5.69 & 0.3375 & +0.0225\\
Demographic & Hires & 0.3125 & 0.3100 & $-$5.68 & 0.3375 & +0.0250\\
Fixed & Absorption & 0.3100 & 0.3100 & $-$5.77 & 0.3075 & $-$0.0025\\
Fixed & Hires & 0.3075 & 0.3075 & $-$5.76 & 0.3075 & 0\\
\addlinespace
\multicolumn{7}{l}{\textit{OECD upper}}\\
Benchmark model & -- & 0.4850 & 0.4800 & $-$7.09 & 0.4950 & +0.0100\\
Demographic & Absorption & 0.4850 & 0.4850 & $-$6.47 & 0.5075 & +0.0225\\
Demographic & Hires & 0.4850 & 0.4850 & $-$6.45 & 0.5075 & +0.0225\\
Fixed & Absorption & 0.4800 & 0.4800 & $-$6.55 & 0.4825 & +0.0025\\
Fixed & Hires & 0.4800 & 0.4800 & $-$6.54 & 0.4825 & +0.0025\\
\bottomrule
\end{tabular}
\begin{minipage}{.95\textwidth}\footnotesize
Notes: $\sigma=0.23$ and $\lambda=0.5$. ``Stable'' keeps the entry of new cohorts at its initial level, as the stable path does in the benchmark model. ``Zero'' is the Census zero-immigration series. $\bar{\Gcal}$ is the change in the gains from AI per potential worker-year at $\bar\kappa=0.30$ under zero immigration. ``Older $+10$ pp'' raises the initial older share by 10 percentage points under stable entry; in the benchmark model only the composition of exposure changes, and in the other rows the age composition of non-exposed employment changes too. The last column compares its $\kappa^*$ with the stable column. The capacity rule sets the ceiling on exposed employment, and the allocation rule distributes by age the entrants who cannot be hired in exposed jobs. The time step is 0.05 years; halving it, which was done under the absorption rule, moves each optimum by at most 0.0025.
\end{minipage}
\end{table}

Three further checks vary the benefit scenario, the effectiveness of reemployed labor, and the discount rate. Table~\ref{tab:ces_low} uses the Acemoglu adjusted scenario in the CES model. The optimal speeds are very close to zero on both paths, so a difference of a few thousandths is large relative to their level. The loss of gains per worker at a common speed remains modest relative to the reduction at each path's own optimum, which is also affected by the very slow adoption. These are limiting low-benefit cases rather than plausible forecasts of transition duration.

% Generated by closure_tables.py
\begin{table}[!htbp]
\centering
\caption{Low-benefit CES scenario (Acemoglu adjusted)}\label{tab:ces_low}
\small
\setlength{\tabcolsep}{3.5pt}
\begin{tabular}{lcccccc}
\toprule
 & \multicolumn{2}{c}{$\kappa^*$} & \multicolumn{2}{c}{$100\bar{\Gcal}$ at $\bar\kappa$} & \multicolumn{2}{c}{$100\bar{\Gcal}$ at $\kappa^*$}\\
\cmidrule(lr){2-3}\cmidrule(lr){4-5}\cmidrule(lr){6-7}
$\sigma$ & Stable & Zero & Stable & Zero & Stable & Zero\\
\midrule
0.23 & 0.0188 & 0.0151 & 0.347 & 0.327 & 0.014 & 0.006\\
0.35 & 0.0191 & 0.0165 & 0.348 & 0.338 & 0.015 & 0.009\\
0.5 & 0.0195 & 0.0176 & 0.350 & 0.349 & 0.017 & 0.012\\
\bottomrule
\end{tabular}
\begin{minipage}{.96\textwidth}\footnotesize
Notes: $g_A=0.0053$, reference composition, $\lambda=0.5$, and $\bar\kappa=0.30$. Gains per potential worker-year are in percent of initial annual output per worker. Optima are refined on a speed grid of spacing 0.0001 near zero; extending the horizon to 600 years does not change these optima. The speeds imply transitions lasting centuries and should not be read as realistic forecasts. The accompanying CSV reports aggregate gains and net surplus.
\end{minipage}
\end{table}

Table~\ref{tab:scarring} weights each reemployed inflow by earnings retention at the age of reemployment, keeping the transition loss and the calibrated technology scale unchanged. At $\sigma=0.23$ the optimal speed on each path falls by 0.0025 relative to the benchmark, and the gain per potential worker-year at a common speed falls by 6.5 and 7.5 percent under zero immigration in the lower and upper OECD scenarios, respectively. The decoupling between speed and gains survives this alternative treatment.

% Generated by closure_tables.py
\begin{table}[!htbp]
\centering
\caption{Renewal with effective reemployed labor}\label{tab:scarring}
\small
\setlength{\tabcolsep}{3.5pt}
\begin{tabular}{lccccccc}
\toprule
 & & \multicolumn{2}{c}{$\kappa^*$} & \multicolumn{2}{c}{At $\bar\kappa$} & \multicolumn{2}{c}{At $\kappa^*$}\\
\cmidrule(lr){3-4}\cmidrule(lr){5-6}\cmidrule(lr){7-8}
Scenario & $\sigma$ & Stable & Zero & $\Gcal$ & $\bar{\Gcal}$ & $\Gcal$ & $\bar{\Gcal}$\\
\midrule
OECD lower & 0.23 & 0.3125 & 0.3075 & -16.19 & -6.54 & -16.60 & -6.99\\
OECD lower & 0.35 & 0.3125 & 0.3050 & -13.50 & -3.54 & -14.26 & -4.38\\
OECD lower & 0.5 & 0.3100 & 0.3050 & -10.84 & -0.57 & -11.36 & -1.15\\
OECD upper & 0.23 & 0.4825 & 0.4775 & -17.05 & -7.49 & -15.25 & -5.49\\
OECD upper & 0.35 & 0.4825 & 0.4775 & -13.92 & -4.00 & -12.59 & -2.53\\
OECD upper & 0.5 & 0.4850 & 0.4800 & -11.03 & -0.78 & -10.06 & +0.30\\
\bottomrule
\end{tabular}
\begin{minipage}{.96\textwidth}\footnotesize
Notes: Columns under $\bar\kappa=0.30$ and $\kappa^*$ report the percentage change from stable to zero immigration in aggregate and per-potential-worker-year gains. Reemployed inflows are weighted by $\gamma_j$ at the age of reemployment, and the benchmark technology scale $\Gamma$ and transition loss $C$ are unchanged. Reference composition, $\lambda=0.5$. Compare Tables~\ref{tab:kappa_renewal} and~\ref{tab:dividend_renewal}.
\end{minipage}
\end{table}

Table~\ref{tab:discount} changes $\beta$ to 2 and 6 percent, recalculating the remaining productive horizons with the same discount rate and discounting all flows consistently. At $\sigma=0.23$, zero immigration lowers the optimal speed by at most 0.0075, while the gains per potential worker-year at a common speed fall by between 4.2 and 12.2 percent. The sign near $\sigma=0.5$ is sensitive to discounting, as expected: the relative weight of later gains changes. The result for strong complementarity is robust.

% Generated by closure_tables.py
\begin{table}[!htbp]
\centering
\caption{Renewal under alternative discount rates}\label{tab:discount}
\scriptsize
\setlength{\tabcolsep}{3.5pt}
\begin{tabular}{lccccccc}
\toprule
 & & \multicolumn{2}{c}{$\kappa^*$} & \multicolumn{2}{c}{At $\bar\kappa$} & \multicolumn{2}{c}{At $\kappa^*$}\\
\cmidrule(lr){3-4}\cmidrule(lr){5-6}\cmidrule(lr){7-8}
Scenario & $\sigma$ & Stable & Zero & $\Gcal$ & $\bar{\Gcal}$ & $\Gcal$ & $\bar{\Gcal}$\\
\midrule
\multicolumn{8}{l}{\emph{$\beta=2\%$}}\\
OECD lower & 0.23 & 0.3475 & 0.3425 & -27.87 & -10.63 & -27.42 & -10.07\\
OECD lower & 0.35 & 0.3475 & 0.3400 & -22.59 & -4.09 & -22.44 & -3.90\\
OECD lower & 0.5 & 0.3450 & 0.3400 & -17.98 & +1.63 & -17.84 & +1.80\\
OECD upper & 0.23 & 0.4950 & 0.4875 & -29.13 & -12.19 & -27.24 & -9.85\\
OECD upper & 0.35 & 0.4925 & 0.4875 & -23.24 & -4.89 & -21.79 & -3.09\\
OECD upper & 0.5 & 0.4925 & 0.4875 & -18.28 & +1.25 & -17.19 & +2.60\\
\addlinespace
\multicolumn{8}{l}{\emph{$\beta=4\%$}}\\
OECD lower & 0.23 & 0.3150 & 0.3100 & -15.85 & -6.16 & -16.21 & -6.56\\
OECD lower & 0.35 & 0.3125 & 0.3075 & -13.29 & -3.31 & -13.74 & -3.81\\
OECD lower & 0.5 & 0.3125 & 0.3075 & -10.72 & -0.43 & -11.20 & -0.97\\
OECD upper & 0.23 & 0.4850 & 0.4800 & -16.69 & -7.09 & -14.92 & -5.12\\
OECD upper & 0.35 & 0.4850 & 0.4800 & -13.70 & -3.76 & -12.39 & -2.30\\
OECD upper & 0.5 & 0.4850 & 0.4800 & -10.90 & -0.64 & -9.95 & +0.43\\
\addlinespace
\multicolumn{8}{l}{\emph{$\beta=6\%$}}\\
OECD lower & 0.23 & 0.2800 & 0.2750 & -10.28 & -4.16 & -11.71 & -5.69\\
OECD lower & 0.35 & 0.2800 & 0.2725 & -8.85 & -2.63 & -10.74 & -4.65\\
OECD lower & 0.5 & 0.2775 & 0.2725 & -7.20 & -0.86 & -8.51 & -2.26\\
OECD upper & 0.23 & 0.4775 & 0.4725 & -10.88 & -4.80 & -9.58 & -3.41\\
OECD upper & 0.35 & 0.4775 & 0.4725 & -9.14 & -2.93 & -8.21 & -1.95\\
OECD upper & 0.5 & 0.4775 & 0.4725 & -7.32 & -0.99 & -6.70 & -0.33\\
\bottomrule
\end{tabular}
\begin{minipage}{.96\textwidth}\footnotesize
Notes: Columns under $\bar\kappa=0.30$ and $\kappa^*$ report percentage changes from stable to zero immigration. $R_j$ is recalculated using the corresponding $\beta$ and single-age retirement hazards, and $H$ and all discounted flows use the same rate. Reference composition, $\lambda=0.5$; technology and demographic paths fixed. The 300-year horizon is maintained. Absolute gains and net surplus are in the replication CSV.
\end{minipage}
\end{table}

\section{Non-output costs of permanent exit}\label{app:exit}
\begin{figure}[!htbp]
\centering
\includegraphics[width=.65\textwidth]{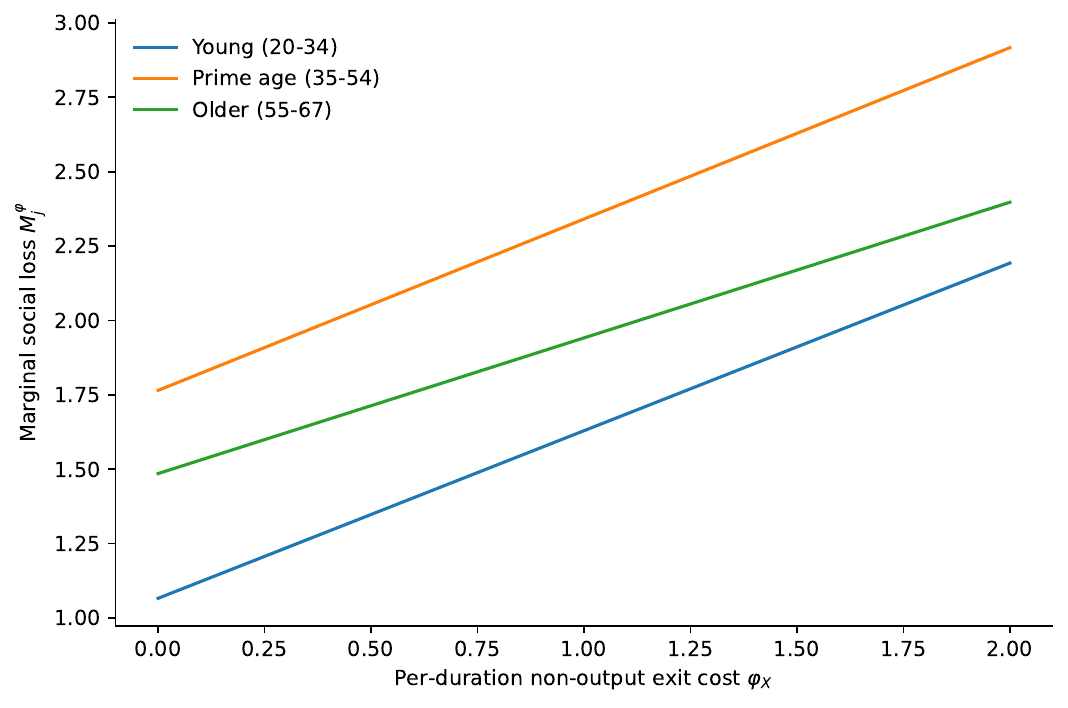}
\caption{Marginal social loss and the non-output cost of permanent exit}\label{fig:phiX}
\fignotes{Marginal loss at $\bar\kappa=0.30$ and $\lambda=0$ as a function of the additional cost $\varphi_X$ per year of permanent nonparticipation.}
\end{figure}

Let $\varphi_X$ be an additional social cost per year of permanent nonparticipation in average-wage units. The marginal loss becomes
\[
 M_j^{\varphi}=M_j+\varphi_XR_jX_{j,\kappa}.
\]
At $\bar\kappa=0.30$ and $\lambda=0$, the slopes $R_jX_{j,\kappa}$ are 0.563, 0.576, and 0.456. An additional per-duration cost therefore raises prime-age marginal loss more than older marginal loss, which widens the benchmark difference. Figure~\ref{fig:phiX} plots $M_j^{\varphi}$ against $\varphi_X$: the gap between prime-age and older exposure widens as the cost rises.

\end{document}